\documentclass[12pt]{article}
\usepackage[margin=1.02in]{geometry}
\usepackage{amsmath,amssymb,amsthm,mathtools,tikz}
\usepackage[section]{placeins}
\usepackage{needspace}
\usetikzlibrary{arrows.meta,decorations.pathreplacing}
\usepackage[hidelinks,hypertexnames=false,pdfusetitle]{hyperref}
\definecolor{amoblue}{HTML}{105D80}
\definecolor{amorust}{HTML}{923F21}
\newcommand{\Z}{\mathbb Z}
\newcommand{\R}{\mathbb R}
\newcommand{\norm}[1]{\lVert#1\rVert}

\newtheorem{theorem}{Theorem}[section]
\newtheorem{lemma}[theorem]{Lemma}
\newtheorem{proposition}[theorem]{Proposition}

\theoremstyle{remark}
\newtheorem{remark}[theorem]{Remark}
\numberwithin{equation}{section}
\allowdisplaybreaks[2]
\title{The complete arithmetic transition\texorpdfstring{\\}{ }for the almost Mathieu operator}
\author{Svetlana Jitomirskaya and Wencai Liu}
\date{}
\begin{document}
\maketitle
\begin{NoHyper}
\renewcommand{\thefootnote}{}
\footnotetext{\textit{Key words and phrases.} Almost Mathieu operator, arithmetic spectral transition,
frequency resonance, phase resonance, Anderson localization, singular continuous spectrum.\par
\textit{2020 Mathematics Subject Classification.} Primary 47A10. Secondary 81Q10, 47B39.}
\end{NoHyper}

\begin{abstract}
We determine the complete arithmetic spectral transition diagram of the almost Mathieu
operator. Previously, the sharp transition was known only under strong
arithmetic restrictions, such as the absence of exponential frequency
or phase resonances. For every irrational frequency \(\alpha\) and
phase \(\theta\), we introduce \emph{arithmetic resonance pressure}
\(R(\alpha,\theta)\) through an explicit product of frequency and phase small
divisors and show a sharp transition between pure point and singular continuous spectrum
in the supercritical regime at \(L=R\), where \(L\) is the Lyapunov exponent. 
\end{abstract}

\section{Introduction}\label{sec:main}

The almost Mathieu operator acts on \(\ell^2(\Z)\) by
\begin{equation}\label{am}
 (H_{\lambda,\alpha,\theta}u)(\ell)
 =u(\ell+1)+u(\ell-1)+v(\theta+\ell\alpha)u(\ell),
 \qquad \ell\in\Z,
\end{equation}
where \(v(\theta)=2\lambda\cos 2\pi\theta\),
\(\alpha\in\R\setminus\mathbb Q\), \(\theta\in\R\), and
\(\lambda\in\R\setminus\{0\}\). It arose from the tight-binding
description of an electron on a two-dimensional lattice in a uniform
perpendicular magnetic field. In the Peierls reduction with the Landau
gauge, the normalized magnetic flux \(\alpha\) becomes the frequency of
a one-dimensional quasiperiodic potential, bringing the arithmetic of a
physical parameter directly into the spectral problem. We refer to the
ICM 2022 survey \cite{JitICM22} for the physics background and references
to the literature before 2022.

The history of the spectral diagram of the almost Mathieu operator in
terms of its three parameters \((\lambda,\alpha,\theta)\) is a story of
(partially) false conjectures. 
It started with Aubry and Andr\'e who
introduced the powerful tool of Aubry duality and predicted a
metal-insulator transition from absolutely continuous to pure point
spectrum at the self-dual coupling \(|\lambda|=1\), for all
irrational frequencies and phases \cite{AA80}. It was almost immediately
disproved by Avron and Simon who showed that not only the coupling but also arithmetic of the frequency matters in the
supercritical regime: at sufficiently Liouville frequencies the frequency
resonances destroy localization and the spectrum is purely singular
continuous for almost every phase \cite{AS82}. However, it was correct in the a.e. sense
\cite{J99} and it was this conjecture that inspired not only Barry
Simon but the entire ``almost periodic flu'' \cite{flu} that keeps
only getting more contagious  with time.

Soon after disproving this Aubry--Andr\'e conjecture, Barry Simon made a
number of conjectures of his own \cite{XV}. Those have proved extremely
influential and, in particular, lured significant young talent to the
field. The one on spectral decomposition (predicting singular continuous
spectrum also at subcritical \(\lambda\) for Liouville \(\alpha\)) was
disproved less than a decade later by Yoram Last \cite{Last93}.
In the subcritical regime, Aubry and Andr\'e had been right after all,
as Avila eventually proved for every irrational frequency and phase
\cite{AvilaAC}.

However, in the supercritical regime the picture became even more
complicated when it was shown in \cite{JS} that not only frequency but also phase resonances,  even for Diophantine
frequencies, can 
produce purely singular continuous spectrum.

The false conjecture that lasted the longest was due to the first author
who predicted in \cite{Jit95} that those frequency and phase resonances
are the only possible obstacles to localization, and point vs sc spectrum
is determined by whether the Lyapunov growth beats their combined
exponential strength. Introducing frequency and phase resonance
exponents, \(\beta(\alpha)\) and \(\delta(\alpha,\theta)\), she predicted
the sharp transition at \(L=\delta+\beta\), where
\(L=\ln|\lambda|\).

This also motivated significant research,
with, in particular, the edge case of pure frequency resonances,
\(\delta(\alpha,\theta)=0\), getting a life of its own. It prompted the
collaboration of the authors of \cite{AJ} on the proof of the
Ten Martini Problem \cite{AJ,AJsolving}, was eventually proved in
\cite{AYZ,JL18}, leading also to the discovery of remarkable
universality in the structure of eigenfunctions, and is now known as the
AAJ conjecture.

It is now
conjectured to be universal for large sets of quasiperiodic potentials
and was proved to hold for all Type I operators for almost every
phase \cite{GJ} and very large classes of monotone potentials
\cite{JK,JKdeloc,JLS}. The other edge case of pure phase resonances
\(\beta(\alpha)=0\) was established in \cite{JL24}. A further case
where the conjecture was proved true as stated in \cite{Jit95} is
that of completely resonant phases\footnote{ This case is particularly important for the ten martini considerations, see \cite{AJsolving}}
\(2\theta\in\alpha\Z+\Z\), for which \(\delta=\beta\): the second
author proved the sharp transition  in \cite{LiuComp,doubled}.

The fact that the conjecture, as stated, was false in general was found
by the second author in \cite{LiuDist}, some 30 years after its
formulation. He showed that not only the strength but also the
mutual positions of frequency and phase resonances play a role. Further
counterexamples were presented in \cite{huy}.

 In retrospect, the correct conjecture should have been obvious already
in 1994, from the first author's localization proof in \cite{Jit94}.
Its Lagrange interpolation argument contains the very small-denominator
product that determines the transition below, and it was precisely this
product that led to her conjecture in \cite{Jit95}. By separating the
frequency and phase resonances, she simply misinterpreted how they
combine. She did not return to the conjecture until prompted by Artur
Avila in connection with the Ten Martini Problem \cite{AJsolving},
when the focus was only on the edge case of the arithmetic transition
in frequency. This focus led to entrenching the practice of treating
frequency and phase resonances separately in the subsequent work of
the community.

Here we present the correct threshold, introducing the new\footnote{ Which should have been old} quantity
\(R(\alpha,\theta)\) that we call the resonance pressure. It does in some
sense redeem the prediction of \cite{Jit95} because \(R(\alpha,\theta)\)
does represent the combined strength of frequency and phase resonances,
while taking their mutual positions into account.

For \(t\in\R\), put \(\norm{t}_{\R/\Z}=\min_{m\in\Z}|t-m|\). Define
\begin{align}
 \beta(\alpha)&=\limsup_{\ell\to\infty}
       \frac{-\ln\norm{\ell\alpha}_{\R/\Z}}{\ell}\label{eq:beta-exponent}\\
\shortintertext{and}
 \delta(\alpha,\theta)&=\limsup_{|\ell|\to\infty}
       \frac{-\ln\norm{2\theta+\ell\alpha}_{\R/\Z}}{|\ell|}.\label{eq:delta-exponent}
\end{align}
 Write \(\beta=\beta(\alpha)\), \(\delta=\delta(\alpha,\theta)\), and \(R=R(\alpha,\theta)\).

Write \(H_\theta\) for \(H_{\lambda,\alpha,\theta}\) and put
\(L=\ln|\lambda|\); the Lyapunov exponent on the spectrum is
\(\max\{L,0\}\) \cite{BJ}.
For each \(N\ge1\), define
\begin{align}
 C_N^\pm(\alpha,\theta)
 &=\prod_{j=1}^N |2\sin\pi j\alpha|\,|2\sin\pi(2\theta\pm j\alpha)|\label{eq:product}\\
\shortintertext{and}
 R(\alpha,\theta)&=\max_\pm\limsup_{N\to\infty}
                  \frac{-\ln C_N^\pm(\alpha,\theta)}{N}.\label{eq:joint-exponent}
\end{align}
In \eqref{eq:product}, we replace any vanishing phase factor by \(1\).

For \(2\theta\notin\alpha\Z+\Z\), the elementary identity for the
difference of two cosines gives
\[
 C_N^\pm(\alpha,\theta)
 =\prod_{j=1}^N
   \frac{|v(\theta\pm j\alpha)-v(\theta)|}{|\lambda|}.
\]
Thus this product records exponentially close returns of the phase
(frequency resonances) and exponentially close returns to its reflection
(phase resonances), keeping track of both the strength and the
arrangement of these resonances along the orbit.

\Needspace{12\baselineskip}
Our main result is the following spectral decomposition.

\begin{theorem}\label{th:main}
For every \(\alpha\in\R\setminus\mathbb Q\) and \(\theta\in\R\),
the almost Mathieu operator \(H_{\lambda,\alpha,\theta}\) has
\begin{enumerate}
\renewcommand{\labelenumi}{\textup{(\roman{enumi})}}
\item purely absolutely continuous spectrum if \(|\lambda|<1\)
      \cite{AvilaAC};
\item purely singular continuous spectrum if
      \(1<|\lambda|<e^{R(\alpha,\theta)}\);
\item pure point spectrum with exponentially decaying eigenfunctions if
      \(|\lambda|>e^{R(\alpha,\theta)}\).
\end{enumerate}
\end{theorem}

\begin{remark}
If \(|\lambda|=1\) there is purely singular continuous spectrum
for every irrational \(\alpha\) and every \(\theta\) \cite{Point}.
The \(L=R>0\) case is complicated: already on the frequency
transition line \(L=\beta>0\), pure point and purely singular continuous
spectrum occur for different choices of frequencies and phases
\cite{AJZ}. The general boundary case perhaps awaits a new
(false?) conjecture.
\end{remark}

We have \(R\ge\max\{\beta,\delta\}\) and
\begin{equation}\label{eq:known-cases}
 R=\begin{cases}
   \beta,&\delta=0,\\
   \delta,&\beta=0,\\
   2\beta,&2\theta\in\alpha\Z+\Z .
 \end{cases}
\end{equation}
In these cases the
 earlier prediction \(R=\beta+\delta\) is recovered.
In general, their sum does not give the transition \cite{LiuDist}.
% Theorem~\ref{th:main}\textup{(ii)} holds for \(0<L<\beta\) by \cite[Theorem~3.1]{AYZ}
% and for \(0<L<\delta\) by \cite[Theorem~4.1]{JL24}.
% If \(2\theta\in\alpha\Z+\Z\), localization for \(L>2\beta\) follows from \cite[Theorem~1.1]{LiuComp},
% and \cite[Corollary~1.2]{doubled} excludes eigenvalues for \(0<L<2\beta\).
% For \(L>0\), \(\sigma_{\mathrm{ac}}(H_\theta)=\varnothing\) for every \(\theta\) by Kotani theory and \cite[Theorem~1.5]{LS}.
Henceforth we assume \(2\theta\notin\alpha\Z+\Z\).

\subsection*{Strategy of the proof}

\noindent\textbf{Localization.}
Earlier proofs,  \cite{J99},\cite{AJ}, and others, culminating in the solutions of the edge cases in \cite{JL18,JL24} focused on small denominators in Green's formula and
 bounded the numerators by the Lyapunov exponent.
In~\cite{LiuComp}, the second author introduced two new ideas.
One is to use frequency resonances to sharpen the numerator bounds.
The other is the numerator--denominator exchange used in
Lemma~\ref{lem:fixed-cell}. A large numerator of one Green's function
can serve as the denominator of another.

Here we show that phase resonances can also give much smaller numerators.
Normalize the generalized eigenfunction by \(u(0)=1\).
Exponential decay at nonresonant sites on one side of the origin
(Lemma~\ref{lem:corridor}) offsets the growth on the other.
This gives the sharper numerator bounds in
Lemma~\ref{lem:resonant-centered-transfer}.

Another new ingredient is a uniform way to count small divisors in
Lagrange interpolation. We count frequency resonances by taking
differences of the interpolation indices and phase resonances by
taking sums. Both counts reduce to elementary arithmetic modulo \(q_n\).

We choose \(I_1,I_2\) according to the resonance.
To prove decay at the phase resonance \(K\), we take \(I_2=K-I_1\)
and use the argument of~\cite{JL24} with sharper upper bounds on the
numerators. To prove decay at \(jq_n\), we take \(I_2=jq_n+I_1\)
as in~\cite{JL18} and iterate
the estimates at multiples of \(q_n\).

\medskip
\noindent\textbf{Singular continuous spectrum.}
The sharper numerator bounds also improve the transfer matrix estimates.
For \(0<L<R\), \eqref{eq:product} leads to two cases.

In the frequency resonance case, we use Gordon's three-block argument
at scale \(q_n\) as in~\cite[Appendix~A]{JL18}. Here phase resonances
give a sharper upper bound on the transfer matrix norm.

In the phase resonance case, we compare \(u(j)\) with \(u(K-j)\) by
the Wronskian argument of~\cite{JL24}. To transfer the error from
\(K/2\) to the origin, we use the sharper bounds on transfer matrix
norms provided by both frequency and phase resonances.
\par

\medskip

\section{Preliminaries}\label{sec:preliminaries}

  We recall the standard setup for the AMO localization argument
going back to \cite{Jit94,J99}, following the presentation in
\cite[Section~2--3]{LiuDist}.

Throughout, \(C\) denotes a large positive constant and \(c,c_1,\sigma,\tau\) denote small positive constants.
The constant \(\varepsilon>0\) is arbitrarily small. Both \(C\) and \(\varepsilon\) may change even within the same formula.
We take \(n\) sufficiently large depending on \(\varepsilon\) and the fixed parameters.

It remains to prove the supercritical assertions in parts \textup{(ii)} and \textup{(iii)} of
Theorem~\ref{th:main}. We may take \(\lambda>1\), since \(H_{\lambda,\alpha,\theta}=H_{-\lambda,\alpha,\theta+1/2}\)
and \eqref{eq:product} is invariant under \(\theta\mapsto\theta+1/2\).
Fix \(E\in\sigma(H_\theta)\) and a real generalized eigenfunction \(u\) satisfying
\begin{align}
 H_\theta u&=Eu\label{eq:eigen-equation}\\
\shortintertext{and}
 |u(y)|&\le C(1+|y|),\qquad y\in\Z .\label{eq:normalized-growth}
\end{align}
Without loss of generality assume \(u(0)=1\).
Write \(U(y)=(u(y),u(y-1))^{\mathsf T}\).
For Theorem~\ref{th:main}\textup{(iii)} it suffices to prove exponential decay of every
\(u\) satisfying \eqref{eq:eigen-equation}--\eqref{eq:normalized-growth}.

For \(x_1\le x_2\) in \(\Z\), let \(H_{[x_1,x_2]}(\theta)\) be the Dirichlet
restriction of \(H_\theta\) to \([x_1,x_2]\). Define
\[
 P_{[x_1,x_2]}(\theta)=\det(E-H_{[x_1,x_2]}(\theta)).
\]
Write \(P_k(\theta)=P_{[0,k-1]}(\theta)\) for \(k\ge0\). We omit \(\theta\)
when the phase is fixed. For \(k=x_2-x_1+1\),
\begin{equation}\label{eq:interval-phase}
 P_{[x_1,x_2]}(\theta)=P_k(\theta+x_1\alpha).
\end{equation}

For \(k\ge1\), let
\begin{align*}
 A^E(\theta)&=\begin{pmatrix}E-v(\theta)&-1\\1&0\end{pmatrix}\\
\shortintertext{and}
 A^E_k(\theta)&=A^E(\theta+(k-1)\alpha)\cdots A^E(\theta).
\end{align*}
Take \(A^E_0=\mathrm{Id}\) and \(A^E_{-k}(\theta)=A^E_k(\theta-k\alpha)^{-1}\).
If \(H_\theta\varphi=E\varphi\), then for \(y,k\in\Z\),
\[
 \begin{pmatrix}\varphi(y+k)\\ \varphi(y+k-1)\end{pmatrix}
 =A^E_k(\theta+y\alpha)
 \begin{pmatrix}\varphi(y)\\ \varphi(y-1)\end{pmatrix}.
\]
For \(k\ge2\),
\begin{equation}\label{eq:det-transfer}
 A^E_k(\theta)=
 \begin{pmatrix}P_k(\theta)&-P_{k-1}(\theta+\alpha)\\
                 P_{k-1}(\theta)&-P_{k-2}(\theta+\alpha)\end{pmatrix}.
\end{equation}
For \(E\in\sigma(H_\theta)\), the Lyapunov exponent is \(L=\ln|\lambda|\).
For every \(\varepsilon>0\),
\begin{equation}\label{eq:transfer-upper}
 \sup_{\theta\in\R/\Z}\norm{A^E_k(\theta)}
 \le C_\varepsilon e^{(L+\varepsilon)|k|},\qquad k\in\Z .
\end{equation}
By \eqref{eq:interval-phase}--\eqref{eq:transfer-upper}, for \(x_2-x_1\) sufficiently large,
\begin{equation}\label{eq:det-upper}
 \sup _{\theta\in\R}|P_{[x_1,x_2]}(\theta)|\le e^{(L+\varepsilon)(x_2-x_1)}.
\end{equation}
If \(H_\theta\varphi=E\varphi\) and \(|y-z|\) is sufficiently large, then by \eqref{eq:transfer-upper},
\begin{equation}\label{eq:solution-upper}
 \left\lVert\begin{pmatrix}\varphi(y)\\ \varphi(y-1)\end{pmatrix}\right\rVert
 \le e^{(L+\varepsilon)|y-z|}
 \left\lVert\begin{pmatrix}\varphi(z)\\ \varphi(z-1)\end{pmatrix}\right\rVert .
\end{equation}
 
Assume \(P_{[x_1,x_2]}\ne0\) and let \(G_{[x_1,x_2]}=(H_{[x_1,x_2]}(\theta)-E)^{-1}\).
By Cramer's rule, for \(y\in[x_1,x_2]\),
\begin{align*}
 |G_{[x_1,x_2]}(x_1,y)|&=\left|\frac{P_{[y+1,x_2]}}{P_{[x_1,x_2]}}\right|\\
\shortintertext{and}
 |G_{[x_1,x_2]}(y,x_2)|&=\left|\frac{P_{[x_1,y-1]}}{P_{[x_1,x_2]}}\right|.
\end{align*}
For \(H_\theta\varphi=E\varphi\) on \([x_1,x_2]\) and \(y\in[x_1,x_2]\), the difference equation gives Green's formula
\begin{equation}\label{eq:green-formula}
 P_{[x_1,x_2]}\varphi(y)
 =P_{[x_1,y-1]}\varphi(x_2+1)+P_{[y+1,x_2]}\varphi(x_1-1).
\end{equation}
This identity also holds when \(P_{[x_1,x_2]}=0\).

 The following estimate follows from the Lagrange interpolation
argument going back to \cite{Jit94}; see also
\cite[Lemma~9.3]{AJ}. Following the second author's treatment in
\cite{LiuETDS}, we keep the individual interpolation weights
and use the formulation stated in \cite[Lemma~3.2]{LiuDist}.
\begin{lemma}[Lagrange interpolation ]\label{lem:lagrange}
Let \(\ell\ge1\) be an integer. Assume the numbers \(\cos 2\pi\theta_j\), \(1\le j\le \ell+1\), are distinct.
For \(1\le j\le \ell+1\), define
\begin{equation}\label{eq:lagrange-weight}
 \operatorname{Lag}_j=\ln\max_{x\in[-1,1]}
 \prod_{\substack{1\le m\le \ell+1\\m\ne j}}
 \frac{|x-\cos 2\pi\theta_m|}{|\cos 2\pi\theta_j-\cos 2\pi\theta_m|}.
\end{equation}
Then for some \(1\le j\le \ell+1\),
\begin{equation}\label{eq:lagrange-det}
 \left|P_{\ell}\!\left(\theta_j-\tfrac{\ell-1}{2}\alpha\right)\right|
 \ge \frac{e^{\ell L-\operatorname{Lag}_j}}{\ell+1}.
\end{equation}
\end{lemma}

\section{Arithmetic estimates}\label{sec:arith-common}

Let \(p_n/q_n\) be the continued fraction convergents of \(\alpha\) and put \(h_n=q_n\alpha-p_n\). Then
\begin{align}
 q_{n+1}&<|h_n|^{-1}<q_{n+1}+q_n\label{eq:cf-approx}\\
\shortintertext{and}
 \norm{j\alpha}_{\R/\Z}&\ge |h_n|,\qquad j\in\Z,\quad 0<|j|<q_{n+1}.\label{eq:cf-best}
\end{align}
Put
\begin{equation}\label{eq:scale-beta}
 \beta_n=-\frac{\ln|h_n|}{q_n}.
\end{equation}

By \eqref{eq:beta-exponent} and \eqref{eq:cf-approx}--\eqref{eq:scale-beta},
\[
 \beta(\alpha)=\limsup_{n\to\infty}\beta_n
              =\limsup_{n\to\infty}\frac{\ln q_{n+1}}{q_n}.
\]

\subsection{\texorpdfstring{The sites \(jq_n\) and \(jq_n+k\)}{The two sets of resonant sites}}\label{sec:resonant-sites}

Choose \(t\in[-1/2,1/2]\) with
\(2q_n\theta-t\in\Z\). Define \(a_n(\alpha,\theta)\in[0,+\infty]\) by
\begin{equation}\label{eq:scale-phase}
e^{-a_n(\alpha,\theta)q_n}=\norm{2q_n\theta}_{\R/\Z}=|t|.
\end{equation}
At a fixed scale, write \(h=h_n\) and \(a_n=a_n(\alpha,\theta)\).
Choose the unique \(k\in\{0,\ldots,q_n-1\}\) satisfying
\begin{equation}\label{eq:phase-residue-data}
 2q_n\theta-t+kp_n\equiv0\pmod{q_n}.
\end{equation}
By  \eqref{eq:phase-residue-data}  and  \(2\theta\notin\Z\),  one has that $k\neq 0$  and hence \(1\le k<q_n\)  for all sufficiently large \(n\).
By \(q_n\alpha=p_n+h\),
\begin{equation}\label{eq:lattice-frequency}
 (jq_n)\alpha\equiv jh\pmod{\Z},\qquad j\in\Z.
\end{equation}
For \(z\in k+q_n\Z\), by \eqref{eq:phase-residue-data},
\begin{align}
2\theta+z\alpha
&\equiv \frac{t-kp_n}{q_n}+\frac{zq_n\alpha}{q_n}\notag\\
&=\frac{t-kp_n+z(q_n\alpha-p_n)+zp_n}{q_n}\notag\\
&=\frac{t+zh+(z-k)p_n}{q_n}\notag\\
&\equiv \frac{t+zh}{q_n}\pmod{\Z}.
\label{eq:lattice-phases}
\end{align}
\begin{lemma}\label{lem:off-resonant-divisors}
Let \(r\in\Z\) satisfy \(|rh|\le 1/4\). Then
\begin{alignat}{2}
 \|r\alpha\|_{\R/\Z}&\ge\frac{1}{4q_n},\qquad &r&\notin q_n\Z\label{eq:frequency-off-residue}\\
\shortintertext{and}
 \|2\theta+r\alpha\|_{\R/\Z}&\ge\frac{1}{4q_n}, &r&\notin k+q_n\Z.\label{eq:phase-off-residue}
\end{alignat}
\end{lemma}

\begin{proof}
If \(r\notin q_n\Z\), write
\[
 r=mq_n+r_1,\quad \text{with }1\le |r_1|\le q_n-1,\quad |m|q_n\le |r|.
\]
By \eqref{eq:cf-approx} and \eqref{eq:cf-best} with \(n-1\),
\[
 \|r_1\alpha\|_{\R/\Z}\ge |h_{n-1}|>\frac{1}{2q_n}.
\]
By \eqref{eq:lattice-frequency} and \(|mh|\le 1/(4q_n)\),
\[
 \|r\alpha\|_{\R/\Z}\ge \|r_1\alpha\|_{\R/\Z}-|mh|>\frac{1}{4q_n}.
\]

If \(r\notin k+q_n\Z\), write
\[
 r=mq_n+k+r_1,\quad \text{with }1\le |r_1|\le q_n-1.
\]
By \eqref{eq:lattice-phases} with \(z=mq_n+k\),
\[
 2\theta+r\alpha
 \equiv \frac{t+(mq_n+k)h}{q_n}+r_1\alpha
 = \frac{t+rh+r_1p_n}{q_n}\pmod{\Z}.
\]
Since \(\norm{r_1p_n/q_n}_{\R/\Z}\ge 1/q_n\) and \(|t+rh|\le3/4\),
\[
 \|2\theta+r\alpha\|_{\R/\Z}
 \ge \left\|\frac{r_1p_n}{q_n}\right\|_{\R/\Z}-\frac{|t+rh|}{q_n}
 \ge \frac{1}{4q_n}.
\]
\end{proof}

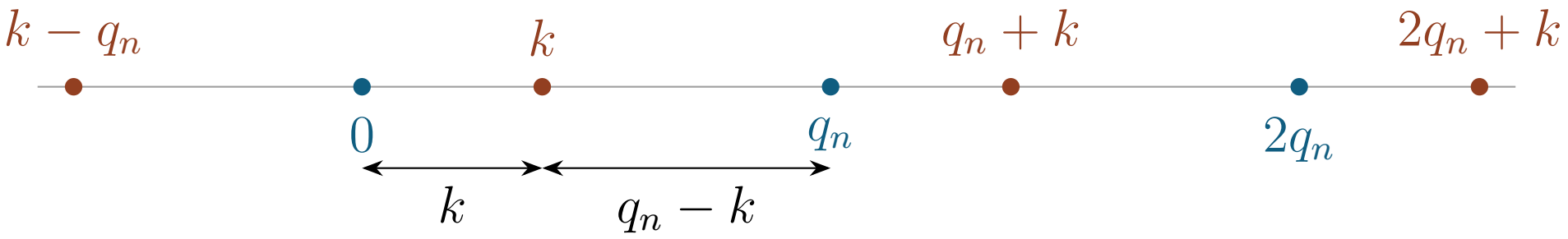
\begin{figure}[htbp]
\centering
\begin{tikzpicture}[x=.29cm,y=.72cm,>=Stealth]
 \draw[gray!75] (-9,0)--(32,0);
 \foreach \p/\site in {0/0,13/q_n,26/{2q_n}} {
   \fill[amoblue] (\p,0) circle(2pt);
   \node[below=3pt,text=amoblue] at (\p,0) {\(\site\)};
 }
 \foreach \p/\site in {-8/{k-q_n},5/k,18/{q_n+k},31/{2q_n+k}} {
   \fill[amorust] (\p,0) circle(2pt);
   \node[above=3pt,text=amorust] at (\p,0) {\(\site\)};
 }
 \draw[<->] (0,-.91)--(5,-.91) node[midway,below] {\(k\)};
 \draw[<->] (5,-.91)--(13,-.91) node[midway,below] {\(q_n-k\)};
\end{tikzpicture}
\caption{Brown sites mark phase resonances and blue sites mark frequency resonances.}
\label{fig:localization-resonances}
\end{figure}

Motivated by \eqref{eq:frequency-off-residue} and \eqref{eq:phase-off-residue},
we define the resonant set shown in Figure~\ref{fig:localization-resonances} by
\[
 \mathcal S=q_n\Z\cup(k+q_n\Z).
\]

For \(p\in\mathcal S\), define
\begin{equation}\label{eq:resonant-divisor}
 D_p=\begin{cases}
 \norm{p\alpha}_{\R/\Z},&p\in q_n\Z,\\
 \norm{2\theta+p\alpha}_{\R/\Z},&p\in k+q_n\Z.
 \end{cases}
\end{equation}

Choose \(K\in k+q_n\Z\) nearest to \(-t/h\). Since consecutive sites in \(k+q_n\Z\) are \(q_n\) apart,
\begin{equation}\label{eq:nearest-K}
 \left|K+\frac{t}{h}\right|\le\frac{q_n}{2}.
\end{equation}
By \eqref{eq:lattice-phases} with \(z=K\),
\begin{equation}\label{eq:rho-at-K}
 \rho:=\frac{t+Kh}{q_n}\equiv 2\theta+K\alpha\pmod{\Z}.
\end{equation}
Since \(2\theta+K\alpha\notin\Z\), \eqref{eq:nearest-K} and \eqref{eq:rho-at-K} give
\begin{equation}\label{eq:rho-bound}
 0<|\rho|=\frac{|h|}{q_n}\left|K+\frac{t}{h}\right|\le\frac{|h|}{2}.
\end{equation}
By \eqref{eq:nearest-K}, \eqref{eq:rho-at-K}, \eqref{eq:scale-beta}, and \eqref{eq:scale-phase},
\begin{align}
 |K|&\le |t/h|+q_n/2=e^{(\beta_n-a_n)q_n}+q_n/2\label{eq:K-upper}\\
\shortintertext{and}
 2\theta+(K+jq_n)\alpha&\equiv \rho+jh\pmod{\Z},\qquad j\in\Z .\label{eq:phase-at-K-translates}
\end{align}
For \(j=k,k-q_n\), \eqref{eq:lattice-phases} gives
\begin{equation}\label{eq:two-phase-errors}
 \norm{2\theta+j\alpha}_{\R/\Z}
 \le |t|/q_n+|h|\le 2e^{-\min(a_n,\beta_n)q_n}.
\end{equation}
By \eqref{eq:delta-exponent}, for finite \(\delta\) and each \(\varepsilon>0\) there is \(c>0\) such that
\begin{equation}\label{eq:delta}
\norm{2\theta+j\alpha}_{\R/\Z}\ge c e^{-(\delta+\varepsilon)|j|},\qquad j\in\Z .
\end{equation}
Put \(d=\min(k,q_n-k)\). For finite \(\delta\), apply \eqref{eq:delta} and
\eqref{eq:two-phase-errors} at \(j\in\{k,k-q_n\}\) with \(|j|=d\) to obtain
\begin{equation}\label{eq:spacing}
\delta d\ge\min(a_n,\beta_n)q_n-\varepsilon q_n .
\end{equation}

\subsection{Sine products}\label{sec:sine-products}
The following proof uses the sine-product estimates and counting arguments
of \cite{AJ}. The choice of the auxiliary index \(n_0\) below is
related to the idea of using earlier continued-fraction denominators
to control small divisors, first implemented by Liu and Yuan
in \cite{LY}.
\begin{lemma}\label{lem:sine-products}
\textup{(i)} Let \(J\) be a finite integer interval.
Then we have
\begin{equation}\label{eq:sine-regular}
 \sup_{x\in\R/\Z}
 \left|\sum_{\substack{j\in J\\\|x+j\alpha\|_{\R/\Z}\ge 1/(10q_n)}}
 \ln|2\sin\pi(x+j\alpha)|\right|\le\varepsilon(|J|+q_n)
\end{equation}
and
\begin{equation}\label{eq:sine-block-upper}
 \sup_{x\in\R/\Z}
 \prod_{j\in J}|2\sin\pi(x+j\alpha)|\le C_\varepsilon e^{\varepsilon |J|}.
\end{equation}

\textup{(ii)} Let \(q_n\le N<q_{n+1}\) and \(m=\lfloor N/q_n\rfloor\).
Then for \(n\) sufficiently large depending on \(\varepsilon\), we have
\begin{equation}\label{eq:product-rank-bound}
 -\ln C_N^+\le(\delta+\varepsilon)N+
 C(m+1)\ln\frac{1}{(m+1)|h|}\quad\text{if }\delta<\infty
\end{equation}
and
\begin{equation}\label{eq:ar-sum}
 e^{-\varepsilon N}\le
 \frac{C_N^+}{\displaystyle\prod_{z\in\mathcal S\cap[1,N]}D_z}
 \le e^{\varepsilon N}\quad\text{if }N|h|\le 1/4.
\end{equation}
\end{lemma}

\begin{proof}
\textup{(i)} Let \(B=[a,a+q_n-1]\) and take \(j_0\in B\) minimizing
\(\norm{x+j\alpha}_{\R/\Z}\) over \(B\). By \cite[Lemma~9.7]{AJ},
\begin{equation}\label{eq:sine-one-block}
 \left|\sum_{j\in B\setminus\{j_0\}}\ln|2\sin\pi(x+j\alpha)|\right|\le C\ln q_n.
\end{equation}
To prove \eqref{eq:sine-block-upper}, fix \(n_0\) so large that
\(\ln 2+C\ln q_{n_0}\le\varepsilon q_{n_0}\).
For any interval \(B\) of \(q_{n_0}\) sites, by \eqref{eq:sine-one-block},
\[
 \prod_{j\in B}|2\sin\pi(x+j\alpha)|
 \le |2\sin\pi(x+j_0\alpha)|e^{C\ln q_{n_0}}
 \le 2e^{C\ln q_{n_0}}\le e^{\varepsilon q_{n_0}}.
\]
Put \(m_0=\lfloor |J|/q_{n_0}\rfloor\) and \(r=|J|-m_0q_{n_0}\).
Applying the above estimate on \(m_0\) successive intervals of \(q_{n_0}\) sites and
\(|2\sin\pi t|\le 2\) at the remaining \(r\) sites, we obtain
\[
 \sup_{x\in\R/\Z}\prod_{j\in J}|2\sin\pi(x+j\alpha)|
 \le 2^r e^{\varepsilon m_0 q_{n_0}}
 \le 2^{q_{n_0}} e^{\varepsilon |J|}.
\]
This gives \eqref{eq:sine-block-upper} with \(C_\varepsilon=2^{q_{n_0}}\).

Let \(B\) and \(j_0\) be as in \eqref{eq:sine-one-block}.
By \eqref{eq:cf-approx} and \eqref{eq:cf-best} with \(n-1\), for \(j\in B\setminus\{j_0\}\),
\begin{equation}\label{eq:sine-separation}
 \norm{x+j\alpha}_{\R/\Z}>\frac{1}{4q_n}.
\end{equation}
By \eqref{eq:sine-one-block} and \eqref{eq:sine-separation},
\begin{equation}\label{eq:sine-truncated-block}
 \left|\sum_{\substack{j\in B\\\norm{x+j\alpha}_{\R/\Z}\ge 1/(10q_n)}}
 \ln|2\sin\pi(x+j\alpha)|\right|\le C\ln q_n.
\end{equation}
Let \(I=[a,b]\subseteq B\). By \eqref{eq:sine-separation}, only \(j_0\) can be omitted from
\(I\) or \(B\setminus I=[b+1,a+q_n-1]\).
By \eqref{eq:sine-block-upper} on each remaining interval and \eqref{eq:sine-truncated-block},
\begin{align}
 \varepsilon q_n
 &\ge \sum_{\substack{j\in I\\\norm{x+j\alpha}_{\R/\Z}\ge 1/(10q_n)}}
 \ln|2\sin\pi(x+j\alpha)|\notag\\*
 &=\sum_{\substack{j\in B\\\norm{x+j\alpha}_{\R/\Z}\ge 1/(10q_n)}}
 \ln|2\sin\pi(x+j\alpha)|
 -\sum_{\substack{j\in B\setminus I\\\norm{x+j\alpha}_{\R/\Z}\ge 1/(10q_n)}}
 \ln|2\sin\pi(x+j\alpha)|\notag\\*
 &\ge -C\ln q_n-\varepsilon q_n.\label{eq:sine-remainder}
\end{align}
Split \(J\) into \(\lfloor |J|/q_n\rfloor\) successive intervals of \(q_n\) sites and a remainder \(I\) with \(|I|<q_n\).
By \eqref{eq:sine-truncated-block} on each interval of \(q_n\) sites and \eqref{eq:sine-remainder} on \(I\), we obtain \eqref{eq:sine-regular}.

\textup{(ii)} Let \(m=\lfloor N/q_n\rfloor\) and fix \(x=0\) or \(2\theta\).
Put
\[
 I=I(x)=\left\{j\in[1,N]:\norm{x+j\alpha}_{\R/\Z}<\frac{1}{10q_n}\right\}.
\]
By \eqref{eq:sine-separation}, \(\#I\le m+1\). By \eqref{eq:sine-regular} with \(J=[1,N]\) and \(\varepsilon/4\),
\[
 \left|\ln\prod_{\substack{j=1\\j\notin I}}^N |2\sin\pi(x+j\alpha)|\right|
 \le \frac{\varepsilon}{4}(N+q_n)\le\frac{\varepsilon}{2}N.
\]
Since \(4\norm{x+j\alpha}_{\R/\Z}\le |2\sin\pi(x+j\alpha)|\le 2\pi\norm{x+j\alpha}_{\R/\Z}\), we obtain
\begin{equation}\label{eq:sine-exceptions}
 \left|\ln\frac{\prod_{j=1}^N|2\sin\pi(x+j\alpha)|}{\prod_{j\in I}\norm{x+j\alpha}_{\R/\Z}}\right|
 \le\frac{\varepsilon}{2}N+C(m+1)\le\varepsilon N.
\end{equation}
To prove \eqref{eq:ar-sum}, assume \(N|h|\le1/4\). By \eqref{eq:frequency-off-residue}, \eqref{eq:phase-off-residue} and \eqref{eq:resonant-divisor},
\[
 I(0)\mathbin{\dot\cup}I(2\theta)=\left\{z\in\mathcal S\cap[1,N]:D_z<\frac{1}{10q_n}\right\}.
\]
By \eqref{eq:product} and \eqref{eq:sine-exceptions} with \(\varepsilon/4\) for \(x=0\) and \(2\theta\),
\[
 \left|\ln\frac{C_N^+}{\displaystyle\prod_{z\in\mathcal S\cap[1,N]}D_z}\right|
 \le \frac{\varepsilon}{2}N+
 \sum_{\substack{z\in\mathcal S\cap[1,N]\\D_z\ge 1/(10q_n)}}\ln\frac{1}{D_z}
 \le \frac{\varepsilon}{2}N+(2m+1)\ln(10q_n).
\]
Here \(\#(\mathcal S\cap[1,N])\le 2m+1\le 3N/q_n\). This gives \eqref{eq:ar-sum}.

To prove \eqref{eq:product-rank-bound}, assume \(\delta<\infty\). Arrange
\(\norm{x+j\alpha}_{\R/\Z}\), \(1\le j\le N\), in increasing order \(d_1\le\cdots\le d_N\).
Since \(\#I\le m+1\),
\[
 \prod_{j\in I}\norm{x+j\alpha}_{\R/\Z}
 =\prod_{j=1}^{\#I}d_j\ge\prod_{j=1}^{m+1}d_j.
\]
By \eqref{eq:cf-best}, the points \(x+\ell\alpha\), \(1\le\ell\le N\), are at least \(|h|\) apart in \(\R/\Z\).
Thus \(2d_{j+1}\ge j|h|\) for \(1\le j\le m\), and
\begin{equation}\label{eq:sine-ranked-tail}
 \prod_{j=2}^{m+1}d_j\ge m!\left(\frac{|h|}{2}\right)^m
 \ge\left(\frac{m|h|}{2e}\right)^m
 \ge\left(\frac{(m+1)|h|}{4e}\right)^m,
\end{equation}
where we used \(m!\ge(m/e)^m\) and \(2m\ge m+1\).
By \eqref{eq:cf-best}, \(d_1\ge |h|\) for \(x=0\). By \eqref{eq:delta}, \(d_1\ge e^{-(\delta+\varepsilon)N}\) for \(x=2\theta\).
By \eqref{eq:sine-exceptions}, \eqref{eq:sine-ranked-tail} and \(m+1\le 2N/q_n\), we obtain
\[
 C_N^+\ge e^{-(\delta+\varepsilon)N}|h|
 \left(\frac{(m+1)|h|}{4e}\right)^{2m}
 \ge e^{-(\delta+\varepsilon)N}\big((m+1)|h|\big)^{2m+1}.
\]
Since \((m+1)|h|\le 2/q_n\), this implies \eqref{eq:product-rank-bound}.
\end{proof}

\section{Nonresonant and resonant sites}\label{sec:nonresonant}

\subsection{Nonresonant sites}

Recall \(\mathcal S=q_n\Z\cup(k+q_n\Z)\) and \(d=\min(k,q_n-k)\).
\Needspace{5\baselineskip}
For \(H_\theta\varphi=E\varphi\), write \(U_\varphi(\ell)=(\varphi(\ell),\varphi(\ell-1))^{\mathsf T}\).

\begin{lemma}\label{lem:corridor}
Let \(Y,\ell\in\Z\) and \(H_\theta\varphi=E\varphi\). Suppose \(d\ge cq_n\) for some fixed \(c>0\).
If \(-q_{n+1}/8\le Yq_n\le\ell\le Yq_n+k\le q_{n+1}/8\), then
\begin{equation}\label{eq:corridor-right}
 \norm{U_\varphi(\ell)}\le e^{\varepsilon q_n}\big(
 e^{-L|\ell-Yq_n|}\norm{U_\varphi(Yq_n)}
 +e^{-L|Yq_n+k-\ell|}\norm{U_\varphi(Yq_n+k)}\big).
\end{equation}
If \(-q_{n+1}/8\le (Y-1)q_n+k\le\ell\le Yq_n\le q_{n+1}/8\), then
\begin{equation}\label{eq:corridor-left}
 \norm{U_\varphi(\ell)}\le e^{\varepsilon q_n}\big(
 e^{-L|\ell-Yq_n|}\norm{U_\varphi(Yq_n)}
 +e^{-L|(Y-1)q_n+k-\ell|}\norm{U_\varphi((Y-1)q_n+k)}\big).
\end{equation}
\end{lemma}

Lemma \ref{lem:corridor} is standard and can be proved based on Lemma \ref{lem:off-resonant-divisors}, and \eqref{eq:sine-regular} and \eqref{eq:sine-block-upper}.
See \cite[Lemma~4.1]{JL18} or \cite[Lemma~2.5]{LiuETDS} for more details.

\subsection{Resonant sites}

\begin{lemma}\label{lem:close-row}
Fix \(c>0\). Let \(\ell\in\mathcal S\) satisfy
\(|\ell|+q_n\le q_{n+1}/8\) and \(D_\ell e^{Ld}\ge e^{cq_n}\).
Then every solution of \(H_\theta\varphi=E\varphi\) satisfies
\begin{equation}\label{eq:resonant-divisor-row}
 \norm{U_\varphi(\ell)}\le D_\ell^{-1}e^{\varepsilon q_n}
 \sum_{\substack{y\in\mathcal S\\0<|y-\ell|\le q_n}}
 e^{-L|\ell-y|}\norm{U_\varphi(y)}.
\end{equation}
\end{lemma}

\begin{proof}
By \eqref{eq:resonant-divisor}, \(D_0=0\) and \(D_\ell\le1/2\). Thus \(\ell\ne0\) and \(Ld\ge cq_n+\ln2\).
Let
\begin{align}
 I_1&=\left[\left\lfloor\tfrac{k}{2}\right\rfloor+1,\
             \left\lfloor\tfrac{k+q_n-1}{2}\right\rfloor\right]\notag\\*
\shortintertext{and}
 I_2&=\begin{cases}
 \left[\ell+\left\lfloor\tfrac{k+1}{2}\right\rfloor,\
       \ell+\left\lfloor\tfrac{k+q_n}{2}\right\rfloor\right],&\ell\in q_n\Z,\\[3pt]
 \left[\ell+\left\lfloor\tfrac{q_n-k+1}{2}\right\rfloor,\
       \ell+\left\lfloor\tfrac{2q_n-k}{2}\right\rfloor\right],&\ell\in k+q_n\Z .
 \end{cases}\label{eq:close-second-list}
\end{align}
The intervals $I_1$ and $I_2$ are disjoint and \(\#(I_1\cup I_2)=q_n\).
Consider \(\theta_j=\theta+(j-q_n/2)\alpha\), 
with \(j\) in \(I_1\cup I_2\).

We prove the case \(\ell\in q_n\Z\) (Figure~\ref{fig:close-intervals}). The case \(\ell\in k+q_n\Z\) is similar.

\begin{figure}[htbp]
\centering
\begin{tikzpicture}[x=1cm,y=1cm,font=\small,>=Stealth]
 \foreach \row/\heightoffset/\dotfill/\leftsite/\mainsite/\rightsite in {
   1/0/white/{k-q_n}/{0}/{k},
   2/-1.85/black/{\ell+k-q_n}/{\ell}/{\ell+k}}{
   \begin{scope}[shift={(0,\heightoffset)}]
    \node[anchor=east] at (-6,0) {\(I_{\row}-q_n/2\)};
    \draw[gray!65] (-5.85,0)--(4.25,0);
    \draw[very thick] (-2.8,0)--(2,0);
    \foreach \x in {-2.8,2}
      \draw[thick,fill=\dotfill] (\x,0) circle (2.4pt);
    \foreach \x/\site/\sitecolor in {-5.6/{\leftsite}/amorust,0/{\mainsite}/amoblue,4/{\rightsite}/amorust}{
      \fill[\sitecolor] (\x,0) circle (2pt);
      \node[below=4pt,text=\sitecolor] at (\x,0) {\(\site\)};
    }
    \foreach \a/\b/\gaplabel in {
      -5.6/-2.8/{-\tfrac{k-q_n}{2}},-2.8/0/{-\tfrac{k-q_n}{2}},
      0/2/{\tfrac{k}{2}},2/4/{\tfrac{k}{2}}}{
      \draw[<->,gray!75] (\a,.28)--(\b,.28)
        node[midway,above=2pt,text=black] {\(\gaplabel\)};
    }
   \end{scope}
 }
\end{tikzpicture}
\caption{Brown dots mark phase resonances and blue dots mark frequency resonances. The intervals \(I_1\) and \(I_2\) (shifted by \(-q_n/2\)) are shown with thick lines.}
\label{fig:close-intervals}
\end{figure}
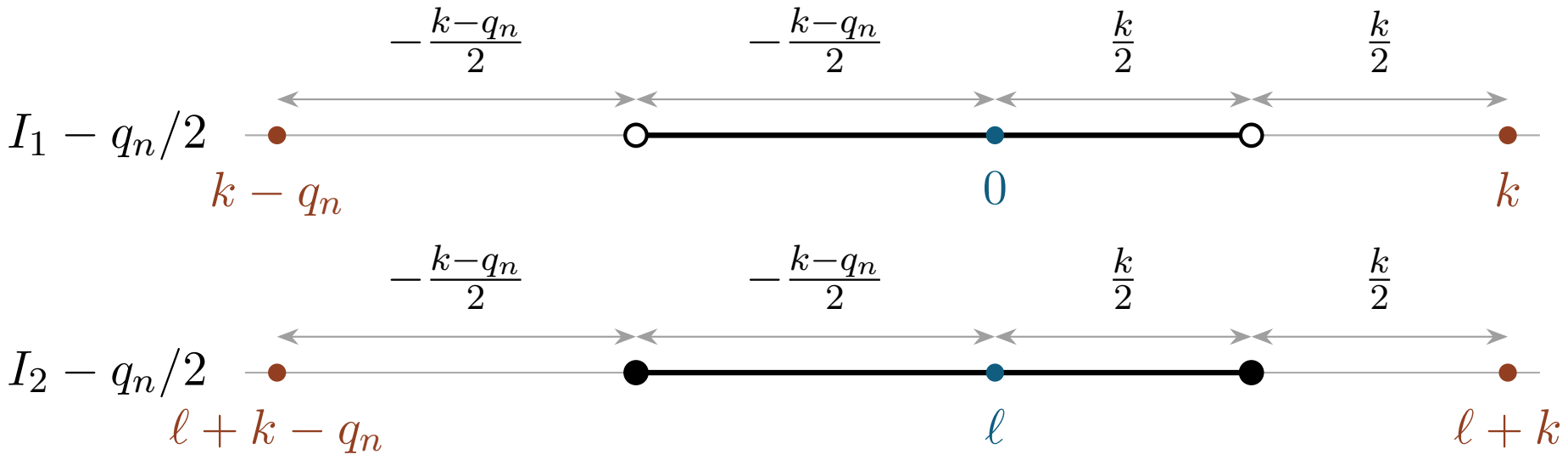

Fix \(j\in I_1\cup I_2\). By \eqref{eq:close-second-list}, for \(m\in I_1\cup I_2\) with \(m\ne j\),
\(j+m-q_n\notin k+q_n\Z\), and \(j-m\in q_n\Z\) only if \(|j-m|=|\ell|\).
By \eqref{eq:frequency-off-residue} and \eqref{eq:phase-off-residue}, we obtain
\begin{align}
 \min_{\substack{m\in I_1\cup I_2\\m\ne j}}
 \norm{\theta_j+\theta_m}_{\R/\Z}
 &\ge \frac{1}{4q_n}\label{eq:close-phase-divisors}\\
\shortintertext{and}
 \min_{\substack{m\in I_1\cup I_2\\m\ne j,\ |j-m|\ne|\ell|}}
 \norm{\theta_j-\theta_m}_{\R/\Z}
 &\ge \frac{1}{4q_n}.\label{eq:close-frequency-divisors}
\end{align}
For each \(j\in I_1\cup I_2\), there is at most one \(m\in I_1\cup I_2\) with \(|j-m|=|\ell|\).
For this pair, \(\norm{\theta_j-\theta_m}_{\R/\Z}=D_\ell\).
In \eqref{eq:lagrange-weight}, applying \eqref{eq:sine-regular} and \eqref{eq:sine-block-upper}, and
by \eqref{eq:close-phase-divisors} and \eqref{eq:close-frequency-divisors}, we obtain 
\begin{equation}\label{eq:close-lagrange-upper}
  \operatorname{Lag}_j\le-\ln D_\ell+\varepsilon q_n.
\end{equation}
By \eqref{eq:lagrange-det}  and \eqref{eq:close-lagrange-upper}, there exists \(j_0\in I_1\cup I_2\) for which
\([x_1,x_2]=[j_0-q_n+1,j_0-1]\) satisfies
\begin{equation}\label{eq:close-det}
 |P_{[x_1,x_2]}|\ge D_\ell e^{L(q_n-1)-\varepsilon q_n}.
\end{equation}

Assume \(j_0\in I_2\).
By \eqref{eq:green-formula} at \(\ell,\ell-1\), \eqref{eq:det-upper}, and \eqref{eq:close-det},
\begin{equation}\label{eq:close-green-upper}
 \begin{aligned}
 D_\ell\norm{U_\varphi(\ell)}
 &\le e^{-L(\ell-x_1+1)+\varepsilon q_n}\norm{U_\varphi(x_1-1)}\\
 &\quad +e^{-L(x_2+1-\ell)+\varepsilon q_n}\norm{U_\varphi(x_2+1)}.
 \end{aligned}
\end{equation}
Applying Lemma~\ref{lem:corridor} at \(x_1-1\) and \(x_2+1\), we obtain from \eqref{eq:close-green-upper}
\begin{equation}\label{eq:resonant-divisor-absorption}
 D_\ell\norm{U_\varphi(\ell)}
 \le e^{\varepsilon q_n}
 \sum_{\substack{y\in\mathcal S\\0<|y-\ell|\le q_n}} e^{-L|\ell-y|}\norm{U_\varphi(y)}
 +e^{-Ld+\varepsilon q_n}\norm{U_\varphi(\ell)}.
\end{equation}
By the assumption that \(D_\ell e^{Ld}\ge e^{cq_n}\), one has 
\(e^{-Ld+\varepsilon q_n}\le D_\ell/2\).
Thus \eqref{eq:resonant-divisor-absorption} implies
\begin{equation}\label{eq:resonant-divisor-absorbed}
 \norm{U_\varphi(\ell)}
 \le D_\ell^{-1}e^{\varepsilon q_n}
 \sum_{\substack{y\in\mathcal S\\0<|y-\ell|\le q_n}} e^{-L|\ell-y|}\norm{U_\varphi(y)}.
\end{equation}

Assume \(j_0\in I_1\). By an argument similar to that for \eqref{eq:resonant-divisor-absorbed}, applied at \(0\) with \(\varphi=u\), we obtain
\[
\norm{U(0)}
 \le D_\ell^{-1}e^{-Ld+\varepsilon q_n}<1.
\]
This is in contradiction with \(u(0)=1\). Thus $j_0\in I_2$ and \eqref{eq:resonant-divisor-absorbed} implies \eqref{eq:resonant-divisor-row}.
\end{proof}

\section{Estimates on numerators and denominators}\label{sec:sharp-numerators}

\subsection{Upper bounds}

For \(0\le x_2-x_1\le Cq_n\), by \eqref{eq:interval-phase}--\eqref{eq:transfer-upper} and standard telescoping,
\begin{equation}\label{eq:num-phase-shift}
 |P_{[x_1,x_2]}(\theta')-P_{[x_1,x_2]}(\theta)|
 \le \norm{\theta'-\theta}_{\R/\Z}e^{L(x_2-x_1)+\varepsilon q_n}.
\end{equation}
By \eqref{eq:interval-phase} and \(q_n\alpha=p_n+h\),
\begin{equation}\label{eq:num-translate}
 P_{[x_1+jq_n,x_2+jq_n]}(\theta')=P_{[x_1,x_2]}(\theta'+jh).
\end{equation}
For \(b\in\Z\), evenness of \(v\) gives
\begin{equation}\label{eq:num-reflection}
 P_{[x_1,x_2]}(\theta')=P_{[b-x_2,b-x_1]}(-\theta'-b\alpha).
\end{equation}

\begin{lemma}\label{lem:prefix}
Let \(\ell,y\) be nonnegative integers with \(\ell+y\le Cq_n\). Then
\begin{equation}\label{eq:num-at-zero}
 |P_{[-\ell,y]}|\le e^{\varepsilon q_n}
      \big(e^{Ly}|u(-\ell-1)|+e^{L\ell}|u(y+1)|\big).
\end{equation}
\end{lemma}
\begin{proof}
By \eqref{eq:green-formula} at \(0\) and \(u(0)=1\),
\[
 P_{[-\ell,y]}=P_{[1,y]}u(-\ell-1)+P_{[-\ell,-1]}u(y+1).
\]
By \eqref{eq:det-transfer}--\eqref{eq:transfer-upper}, we obtain \eqref{eq:num-at-zero}.
\end{proof}

\begin{lemma}\label{lem:resonant-centered-transfer}
Suppose \(q_{n+1}\ge 8q_n\). For every \(z\in\mathcal S\) and every integer \(0\le r\le d/2\),
\begin{equation}\label{eq:resonant-centered-num}
 \|A^E_{2r}(\theta+(z-r)\alpha)\|
 \le e^{\varepsilon q_n}\big(1+D_z e^{2Lr}\big).
\end{equation}
In particular, when \(r=\lfloor d/2\rfloor\), we have \(d-1\le 2r\le d\) and
\[
 e^{-2Lr}\|A^E_{2r}(\theta+(z-r)\alpha)\|
 \le e^{\varepsilon q_n}\big(e^{-Ld}+D_z\big).
\]
\end{lemma}

\begin{proof}
For \(r\le\varepsilon q_n\), \eqref{eq:transfer-upper} implies \eqref{eq:resonant-centered-num} directly.
Assume \(d\ge 2r>2\varepsilon q_n\). By \eqref{eq:interval-phase} and \eqref{eq:det-transfer},
\[
 A^E_{2r}(\theta+(z-r)\alpha)=
 \begin{pmatrix}
 P_{[z-r,z+r-1]}(\theta) & -P_{[z-r+1,z+r-1]}(\theta)\\
 P_{[z-r,z+r-2]}(\theta) & -P_{[z-r+1,z+r-2]}(\theta)
 \end{pmatrix}.
\]
By \eqref{eq:num-translate} and \eqref{eq:num-reflection}, for any \(z\in\mathcal S\) and nonnegative integers \(\ell,y\),
\begin{equation}\label{eq:centered-phase}
 P_{[z-\ell,z+y]}(\theta)=
 \begin{cases}
 P_{[-\ell,y]}(\theta+z\alpha),&z\in q_n\Z,\\
 P_{[-y,\ell]}(-\theta-z\alpha),&z\in k+q_n\Z.
 \end{cases}
\end{equation}
Take \(\ell\in\{r-1,r\}\) and \(y\in\{r-2,r-1\}\).
By \eqref{eq:corridor-right}--\eqref{eq:corridor-left} with \(Y=0\) and \eqref{eq:normalized-growth},
\[
 \max_{r-1\le |x|\le r+1}|u(x)|\le e^{-Lr+\varepsilon q_n}.
\]
Since \(\ell+1,y+1\in\{r-1,r,r+1\}\), by \eqref{eq:num-at-zero},
\[
 \max\{|P_{[-\ell,y]}(\theta)|,|P_{[-y,\ell]}(\theta)|\}
 \le e^{Lr+\varepsilon q_n}\max_{r-1\le |x|\le r+1}|u(x)|
 \le e^{\varepsilon q_n}.
\]
By \eqref{eq:resonant-divisor}, \eqref{eq:num-phase-shift} and \eqref{eq:centered-phase}, we obtain
\[
 |P_{[z-\ell,z+y]}(\theta)|\le e^{\varepsilon q_n}+D_z e^{L(\ell+y)+\varepsilon q_n}.
\]
Since \(\ell+y\le2r-1\), \eqref{eq:det-transfer} gives \eqref{eq:resonant-centered-num}.
\end{proof}

\begin{lemma}\label{lem:reflected-determinants}
Let \(x_1\le x_2\) be integers.

\textup{(i)} Suppose \(x_2-x_1\le Cq_n\) and \(b\in[x_1,x_2]\cap\mathcal S\).
Then
\begin{equation}\label{eq:num-reflected-local}
 |P_{[x_1,x_2]}(\theta)|\le e^{\varepsilon q_n}
 \big(e^{L\max(b-x_1,x_2-b)}
      +D_b e^{L(x_2-x_1)}\big).
\end{equation}
\textup{(ii)} Suppose \([x_1,x_2]\subset[0,q_n]\) or \([x_1,x_2]\subset[-q_n,0]\).
If \(L\ge\delta\) and \(\norm{\theta'-\theta}_{\R/\Z}\le e^{-\min(a_n,\beta_n)q_n}\), then
\begin{equation}\label{eq:num-reflected}
 \norm{A^E_{x_2-x_1+1}(\theta'+x_1\alpha)}
 \le e^{(L-\min(a_n,\beta_n)+\varepsilon)q_n}.
\end{equation}
\end{lemma}

\begin{proof}
\textup{(i)} Let \(\ell=b-x_1\) and \(y=x_2-b\). By \eqref{eq:normalized-growth} and \eqref{eq:num-at-zero},
\[
 \max\{|P_{[-\ell,y]}(\theta)|,|P_{[-y,\ell]}(\theta)|\}
 \le e^{L\max\{\ell,y\}+\varepsilon q_n}.
\]
By \eqref{eq:resonant-divisor}, \eqref{eq:num-phase-shift} and \eqref{eq:centered-phase} with \(z=b\), we obtain
\[
 |P_{[x_1,x_2]}(\theta)|
 \le e^{L\max\{\ell,y\}+\varepsilon q_n}+D_b e^{L(\ell+y)+\varepsilon q_n},
\]
which gives \eqref{eq:num-reflected-local}.

\textup{(ii)} For \(x_2-x_1\le1\), \eqref{eq:num-reflected} follows from
\eqref{eq:transfer-upper}, \eqref{eq:spacing} and \(2d\le q_n\).
Assume \(x_2-x_1\ge2\). Take \(b=k\) if \([x_1,x_2]\subset[0,q_n]\) and \(b=k-q_n\) otherwise.
Since \(\max\{k,q_n-k\}=q_n-d\),
\[
 \begin{cases}
 x_2-x_1\le q_n-d,& b\notin[x_1,x_2],\\
 \max\{b-x_1,x_2-b\}\le q_n-d,& b\in[x_1,x_2].
 \end{cases}
\]
By \eqref{eq:interval-phase}--\eqref{eq:transfer-upper} in the first case and \eqref{eq:num-reflected-local} in the second,
\[
 |P_{[x_1,x_2]}(\theta)|\le e^{(L+\varepsilon)q_n}\bigl(e^{-Ld}+D_b\bigr).
\]
By \eqref{eq:num-phase-shift}, we obtain
\begin{equation}\label{eq:num-reflected-shift}
 |P_{[x_1,x_2]}(\theta')|
 \le e^{(L+\varepsilon)q_n}
 \bigl(e^{-Ld}+D_b+\|\theta'-\theta\|_{\R/\Z}\bigr).
\end{equation}
By \eqref{eq:two-phase-errors}, \eqref{eq:spacing}, \(L\ge\delta\) and the assumption on \(\theta'\),
\begin{equation}\label{eq:num-reflected-error}
 e^{-Ld}+D_b+\|\theta'-\theta\|_{\R/\Z}
 \le e^{-(\min(a_n,\beta_n)-\varepsilon)q_n}.
\end{equation}
By \eqref{eq:num-reflected-shift} and \eqref{eq:num-reflected-error}, we obtain
\[
 |P_{[x_1,x_2]}(\theta')|\le e^{(L-\min(a_n,\beta_n)+\varepsilon)q_n}.
\]
The other three entries in \eqref{eq:det-transfer} can be estimated similarly.
Thus we obtain \eqref{eq:num-reflected}.
\end{proof}

\subsection{A lower bound on \texorpdfstring{\([1,q_n-1]\)}{[1, q\_n-1]}}

\begin{lemma}\label{lem:fixed-cell}
Fix \(c>0\). Suppose \(\beta_n-a_n\ge c\) and \(L-2a_n\ge c\).
Then for all \(\theta'\) with \(\|\theta'-\theta\|_{\R/\Z}\le e^{-(a_n+c/2)q_n}\), we have
\begin{equation}\label{eq:fixed-cell}
 |P_{[1,q_n-1]}(\theta')|\ge e^{(L-a_n-\varepsilon)q_n}.
\end{equation}
\end{lemma}

\begin{proof}
Let \(\theta_j=\theta+(j-q_n/2)\alpha\), \(1\le j\le q_n\).
Since \(\beta_n-a_n\ge c\),
\begin{equation}\label{eq:fixed-small-shift}
 q_n|h|\le \frac{|t|}{2}\le \frac14.
\end{equation}
Fix \(1\le j\le q_n\). By \eqref{eq:frequency-off-residue} and \eqref{eq:phase-off-residue}, among
\(\norm{\theta_j\pm\theta_m}_{\R/\Z}\), \(1\le m\le q_n\), \(m\ne j\), only
\(\norm{\theta_j+\theta_m}_{\R/\Z}\) with \(j+m-q_n\in k+q_n\Z\) can be less than \(1/(4q_n)\).
There is at most one such \(m\). By \eqref{eq:lattice-phases} and \eqref{eq:fixed-small-shift},
\begin{equation}\label{eq:fixed-exception}
 \norm{\theta_j+\theta_m}_{\R/\Z}
 =\frac{|t+(j+m-q_n)h|}{q_n}\ge\frac{|t|}{2q_n}.
\end{equation}
By \eqref{eq:lagrange-weight}, \eqref{eq:sine-regular}--\eqref{eq:sine-block-upper} and \eqref{eq:fixed-exception},
\(\operatorname{Lag}_j\le a_nq_n+\varepsilon q_n\).
By \eqref{eq:lagrange-det}, there exists \(1\le s\le q_n\) for which \(J_s=[s-q_n+1,s-1]\) satisfies
\begin{equation}\label{eq:fixed-large-translate}
 |P_{J_s}(\theta)|\ge e^{(L-a_n-\varepsilon)q_n}.
\end{equation}

\Needspace{8\baselineskip}
Assume \(1\le s\le q_n/2\) (Figure~\ref{fig:cell-cuts}).
Let \(I_0=[1,q_n-1]\).
Since \(u(0)=1\), by \eqref{eq:green-formula} at \(0\in J_s\) and \(s\in I_0\),
\begin{align}
 P_{J_s}(\theta)&=P_{[s-q_n+1,-1]}(\theta)u(s)+P_{[1,s-1]}(\theta)u(s-q_n)\label{eq:far-exchange-first}\\*
\shortintertext{and}
 P_{I_0}(\theta)u(s)&=P_{[s+1,q_n-1]}(\theta)+P_{[1,s-1]}(\theta)u(q_n).\label{eq:far-exchange-second}
\end{align}
Here \(P_{[1,0]}(\theta)=1\) for \(s=1\).
By \eqref{eq:normalized-growth}--\eqref{eq:transfer-upper} and \(L-2a_n\ge c\),
\begin{equation}\label{eq:fixed-short}
 |P_{[1,s-1]}(\theta)|\bigl(|u(s-q_n)|+|u(q_n)|\bigr)
 \le e^{(L/2+\varepsilon)q_n}\le e^{(L-a_n-c/2+\varepsilon)q_n}.
\end{equation}
By \eqref{eq:normalized-growth}, \eqref{eq:fixed-large-translate}, \eqref{eq:far-exchange-first} and \eqref{eq:fixed-short}, we obtain
\begin{equation}\label{eq:fixed-left-long}
 |P_{[s-q_n+1,-1]}(\theta)|\ge e^{(L-a_n-\varepsilon)q_n}.
\end{equation}

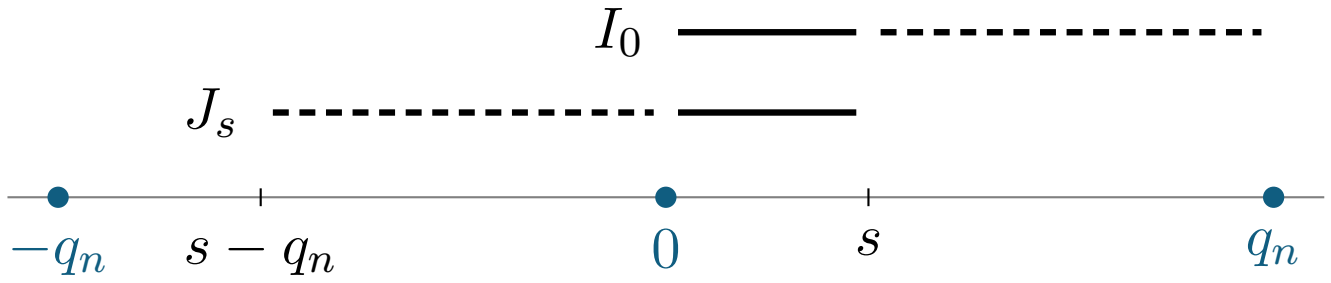
\begin{figure}[htbp]
\centering
\begin{tikzpicture}[x=.67cm,y=.59cm,font=\small]
 \draw[gray] (-6.5,0)--(6.5,0);
 \foreach \p/\site in {-6/{-q_n},0/0,6/{q_n}}{
    \fill[amoblue] (\p,0) circle (2pt);
    \node[below=2pt,text=amoblue] at (\p,0) {\(\site\)};}
 \foreach \p/\site in {-4/{s-q_n},2/s}{
    \draw (\p,-.1)--(\p,.1);
    \node[below=2pt] at (\p,0) {\(\site\)};}
 \draw[very thick,densely dashed] (-3.88,.95)--(-.12,.95);
 \draw[very thick] (.12,.95)--(1.88,.95);
 \node[left] at (-4,.95) {\(J_s\)};
 \draw[very thick] (.12,1.85)--(1.88,1.85);
 \draw[very thick,densely dashed] (2.12,1.85)--(5.88,1.85);
 \node[left] at (0,1.85) {\(I_0\)};
\end{tikzpicture}
\caption{The dashed intervals satisfy \([s-q_n+1,-1]+q_n=[s+1,q_n-1]\).}
\label{fig:cell-cuts}
\end{figure}

By \eqref{eq:num-phase-shift}, \eqref{eq:num-translate}, \eqref{eq:fixed-left-long} and \(\beta_n-a_n\ge c\),
\begin{equation}\label{eq:fixed-right-long}
 \begin{aligned}
 |P_{[s+1,q_n-1]}(\theta)|
 &=|P_{[s-q_n+1,-1]}(\theta+h)|\\
 &\ge |P_{[s-q_n+1,-1]}(\theta)|-|h|e^{(L+\varepsilon)q_n}\\
 &\ge e^{(L-a_n-\varepsilon)q_n}.
 \end{aligned}
\end{equation}
By \eqref{eq:normalized-growth}, \eqref{eq:far-exchange-second}, \eqref{eq:fixed-short} and \eqref{eq:fixed-right-long}, we obtain
\begin{equation}\label{eq:fixed-base-phase}
 |P_{I_0}(\theta)|\ge e^{(L-a_n-\varepsilon)q_n}.
\end{equation}
For \(s=q_n\), \eqref{eq:fixed-large-translate} gives \eqref{eq:fixed-base-phase} directly.

If \(q_n/2<s<q_n\), by \eqref{eq:num-reflection}, \(P_{J_s}(\theta)=P_{J_{q_n-s}}(-\theta)\) and
\(P_{I_0}(-\theta)=P_{I_0}(\theta-h)\).
Applying \eqref{eq:far-exchange-first}--\eqref{eq:fixed-base-phase} to \(u(-\,\cdot)\) with \(q_n-s\) in place of \(s\) gives \eqref{eq:fixed-base-phase} at \(\theta-h\).

Thus for some \(j\in\{0,1\}\), by \eqref{eq:num-phase-shift} and \(\beta_n-a_n\ge c\),
\[
 |P_{I_0}(\theta')|\ge |P_{I_0}(\theta-jh)|-\bigl(e^{-(a_n+c/2)q_n}+|h|\bigr)e^{(L+\varepsilon)q_n}
 \ge e^{(L-a_n-\varepsilon)q_n}.\qedhere
\]
\end{proof}

\section{Proof of localization}\label{sec:localization}

In this section, we prove Theorem~\ref{th:main}\textup{(iii)}.
Assume \(L>R\). In Proposition~\ref{prop:close}, assume \(K>0\).
Write \(K=mq_n+k\) with \(m=\lfloor K/q_n\rfloor\).
Put \(s=(m+1)q_n\) and \(\Delta=(m+1)|h|\).

\subsection{Decay at \texorpdfstring{\(K\)}{K}}

\begin{proposition}\label{prop:close}
Suppose \(\Delta\le e^{-cq_n}\) for some fixed \(c>0\). Then
\begin{equation}\label{eq:near-K-site}
 \|U(K)\|\le e^{-(L-R-\varepsilon)K}.
\end{equation}
\end{proposition}

\begin{proof}
Take \(j\in\{k,k-q_n\}\) with \(|j|=d\). Since \(j=K-mq_n\) or \(j=K-(m+1)q_n\),
by \eqref{eq:rho-bound}, \eqref{eq:phase-at-K-translates} and \eqref{eq:delta},
\[
 C^{-1}e^{-(L+\delta)d/2}\le D_j\le|\rho|+(m+1)|h|\le 2\Delta.
\]
Thus
\begin{equation}\label{eq:joint-gap}
 Ld+\ln\Delta\ge (L-\delta)d/2-C.
\end{equation}
By \eqref{eq:joint-gap} and \(\Delta\le e^{-cq_n}\), there exists \(c'>0\) such that \(d\ge c'q_n\) and
\begin{equation}\label{eq:delta-gap-growth}
 \Delta e^{Ld}\ge e^{c'q_n}.
\end{equation}
Since \(d\le K<s\le K+q_n\), we have \(s\le CK\).
By \eqref{eq:cf-approx} and \(s|h|=q_n\Delta\), \(Cs+q_n\le q_{n+1}/8\) for any fixed \(C\).

Take
\begin{align*}
 I_1&=\left[\left\lfloor\tfrac{K-1}{2}\right\rfloor-s+1,\,
            \left\lfloor\tfrac{K-1}{2}\right\rfloor\right]\cap\Z\\
\shortintertext{and}
 I_2&=\left[\left\lfloor\tfrac K2\right\rfloor+1,\,
            \left\lfloor\tfrac K2\right\rfloor+s\right]\cap\Z=K-I_1.
\end{align*}
Then \(I_1\cap I_2=\varnothing\) and \(\#(I_1\cup I_2)=2s=2(m+1)q_n\).
Each of \(I_1\) and \(I_2\) consists of \(m+1\) consecutive blocks of \(q_n\) sites.

Let \(\theta_j=\theta+j\alpha\), \(j\in I_1\cup I_2\).
By \eqref{eq:rho-at-K} and \eqref{eq:rho-bound},
\[
 \norm{\theta_j+\theta_{K-j}}_{\R/\Z}=\norm{2\theta+K\alpha}_{\R/\Z}=|\rho|.
\]
For \(j'\in I_1\cup I_2\), \(j'\ne j\), we have \(|j\pm j'|\,|h|\le4s|h|\le1/4\).
By \eqref{eq:frequency-off-residue} and \eqref{eq:phase-off-residue}, the only other divisors below \(1/(4q_n)\) are
\begin{alignat}{2}
 \norm{\theta_j-\theta_{j'}}_{\R/\Z}&=|\nu h|,
 &\qquad j-j'&=\nu q_n,\quad \nu\ne0\label{eq:near-K-frequency-divisor}\\*
\shortintertext{and}
 \norm{\theta_j+\theta_{j'}}_{\R/\Z}&=|\rho+\nu h|,
 & j+j'&=K+\nu q_n,\quad \nu\ne0.\label{eq:near-K-phase-divisor}
\end{alignat}
There are \(2m+1\) terms in \eqref{eq:near-K-frequency-divisor} and at most \(2m+1\) in \eqref{eq:near-K-phase-divisor}.
All these divisors are at most \(4\Delta<1/(10q_n)\).
For fixed \(j\) and \(|\nu|\), the only possible values of \(j'\) are \(j\pm|\nu|q_n\) in \eqref{eq:near-K-frequency-divisor}
and \(K-j\pm|\nu|q_n\) in \eqref{eq:near-K-phase-divisor}.
By \eqref{eq:rho-bound}, \(|\rho+\nu h|\ge|\nu h|/2\).
By \eqref{eq:lagrange-weight}, \eqref{eq:sine-regular} and \eqref{eq:sine-block-upper}, we have
\[
 \begin{aligned}
 \operatorname{Lag}_j
 &\le -\ln|\rho|+2\sum_{r=1}^{2m+1}\ln\frac{4}{r|h|}+\varepsilon K\\
 &\le -\ln|\rho|+(4m+2)\ln\frac1\Delta+\varepsilon K,
 \end{aligned}
\]
where we used \((2m+1)!\ge((2m+1)/e)^{2m+1}\) and \((m+1)q_n=s\le CK\).
By \eqref{eq:lagrange-det}, there exists \(j_0\in I_1\cup I_2\) such that for
\([x_1,x_2]=[j_0-s+1,j_0+s-1]\),
\begin{equation}\label{eq:near-K-den}
 |P_{[x_1,x_2]}|\ge |\rho|\Delta^{4m+2}e^{2Ls-\varepsilon K}.
\end{equation}

For \(a,p\in\mathcal S\) with \(a\le p\), put
\[
 W(a,p)=W(p,a)=e^{L(p-a)}\Delta^{\#(\mathcal S\cap(a,p])}.
\]
Recall from \eqref{eq:delta-gap-growth} that \(\Delta e^{Ld}>1\).
Thus for \(a,p,b\in\mathcal S\),
\begin{equation}\label{eq:weight-triangle}
 W(a,b)\le W(a,p)W(p,b),
\end{equation}
with equality if \(p\) is between \(a\) and \(b\).

For \(a,p\in\mathcal S\cap[-4s,4s]\), we claim
\begin{align}
 \|U(p)\|&\le \frac{e^{\varepsilon K}}{\min\{W(p,0),W(p,K)\}}\label{eq:near-K-solution}\\
\shortintertext{and}
 \|A^E_{p-a}(\theta+a\alpha)\|&\le \Delta^{-1}e^{\varepsilon K}W(a,p).\label{eq:near-K-num}
\end{align}

To prove \eqref{eq:near-K-solution}, let \(z\in\mathcal S\) with \(|z|\le Cs\).
If \(\min\{|z|,|z-K|\}>\varepsilon s\), by \eqref{eq:lattice-frequency}, \eqref{eq:rho-bound} and \eqref{eq:phase-at-K-translates},
\(D_z\ge\varepsilon s|h|/(2q_n)=\varepsilon\Delta/2\).
Thus by \eqref{eq:resonant-divisor-row} and \eqref{eq:delta-gap-growth}, with \(c_1=c'/2\),
\begin{equation}\label{eq:near-K-step}
 \|U(z)\|\le e^{\varepsilon q_n}
 \sum_{\substack{w\in\mathcal S\\0<|w-z|\le q_n}}\frac{\|U(w)\|}{W(z,w)}
 \le e^{-c_1q_n}\sum_{\substack{w\in\mathcal S\\0<|w-z|\le q_n}}\|U(w)\|.
\end{equation}
Iterating \eqref{eq:near-K-step} from \(p\) for \(\lceil L|p|/(c_1q_n)\rceil\) steps or until
\(\min\{|w|,|w-K|\}\le\varepsilon s\), we obtain \eqref{eq:near-K-solution} by
\eqref{eq:normalized-growth}, \eqref{eq:transfer-upper} and \eqref{eq:weight-triangle}.

To prove \eqref{eq:near-K-num}, assume \(a<p\) and take \(r=\lfloor d/2\rfloor\).
For \(z\in\mathcal S\cap(a,p)\), by \eqref{eq:lattice-frequency}, \eqref{eq:rho-bound} and \eqref{eq:phase-at-K-translates},
\(D_z\le C\Delta\). By \eqref{eq:delta-gap-growth} and Lemma~\ref{lem:resonant-centered-transfer},
\[
 e^{-2Lr}\|A^E_{2r}(\theta+(z-r)\alpha)\|
 \le e^{\varepsilon q_n}(e^{-Ld}+D_z)\le \Delta e^{\varepsilon q_n}.
\]
Since \(2r\le d\), the intervals \([z-r,z+r-1]\), \(z\in\mathcal S\cap(a,p)\), are disjoint.
By \eqref{eq:transfer-upper} on the remaining intervals and \(q_n\#(\mathcal S\cap(a,p])\le CK\),
\[
 \norm{A^E_{p-a}(\theta+a\alpha)}
 \le e^{L(p-a)+\varepsilon K}\Delta^{\#(\mathcal S\cap(a,p))}
 =\Delta^{-1}e^{\varepsilon K}W(a,p).
\]
This gives \eqref{eq:near-K-num}. For \(a>p\), use \(\|A^{-1}\|=\|A\|\) for \(A\in\mathrm{SL}(2,\R)\).

Take \(b=K\) if \(j_0\in I_2\) and \(b=0\) if \(j_0\in I_1\).
By \eqref{eq:green-formula} and \eqref{eq:near-K-den}, for \(\ell\in\{b,b-1\}\),
\begin{equation}\label{eq:near-K-green}
 |\rho|\Delta^{4m+2}e^{2Ls-\varepsilon K}|u(\ell)|
 \le \max_{\pm}|u(j_0\pm s)|\bigl(|P_{[x_1,\ell-1]}|+|P_{[\ell+1,x_2]}|\bigr).
\end{equation}

\Needspace{13\baselineskip}
Assume \(j_0\in I_2\). Then \(b=K\).
Let \(z_1<z_2\) be consecutive sites of \(\mathcal S\) such that
\(j_0-s\in[z_1,z_2]\).
Since \(-s,K\in\mathcal S\) and \(-s<j_0-s<K\), we have
\(-s\le z_1<z_2\le K\) and \(K<s\le z_1+2s<z_2+2s<3s\).
By Lemma~\ref{lem:corridor},
\begin{equation}\label{eq:near-K-boundary-left}
 |u(j_0-s)|\le e^{-L(j_0-s-z_1)+\varepsilon q_n}\|U(z_1)\|+e^{-L(z_2-j_0+s)+\varepsilon q_n}\|U(z_2)\|.
\end{equation}

By \eqref{eq:near-K-solution} and \eqref{eq:near-K-boundary-left},
\begin{equation}\label{eq:near-K-two-endpoints}
 |u(j_0-s)|\le e^{\varepsilon K}\max_{z\in\{z_1,z_2\}}
 \frac{e^{-L|j_0-s-z|}}{\min\{W(z,0),W(z,K)\}}.
\end{equation}
Since \(j_0\in I_2\), we have \(z_1\le j_0-s\le K/2\).
By \eqref{eq:weight-triangle} and \(K-\mathcal S=\mathcal S\), \(W(z_1,0)\le W(z_1,K)\).
We consider two cases based on the location of \(z_2\) relative to \(K/2\).

\smallskip
\noindent\textbf{Case 1.} \(z_2\le K/2\).
Then \(W(z_2,0)\le W(z_2,K)\). By \eqref{eq:near-K-two-endpoints}, we obtain
\begin{equation}\label{eq:fold-distance}
 |u(j_0-s)|\le e^{\varepsilon K}\max_{z\in\{z_1,z_2\}}
 \frac{e^{-L|j_0-s-z|}}{W(z,0)}.
\end{equation}

\smallskip
\noindent\textbf{Case 2.} \(z_2>K/2\) (Figure~\ref{fig:near-K-left}).
Then \(W(z_2,K)\le W(z_2,0)\).
Since \(z_1+z_2-K\in q_n\Z\) and \(|z_1+z_2-K|\le z_2-z_1<q_n\), we have \(z_1+z_2=K\).

\begin{figure}[!htbp]
\centering
\begin{tikzpicture}[x=1cm,y=1cm,font=\small,>=Stealth]
 \draw[gray!75] (-.45,0)--(13.25,0);
 \draw[thick] (2.8,0)--(10,0);
 \foreach \x in {2.8,6.4,10}
   \draw[gray!70,densely dashed] (\x,.06)--(\x,.64);
 \foreach \a/\b in {2.8/6.4,6.4/10}
   \draw[<->] (\a,.55)--(\b,.55) node[midway,above=1pt] {\(\tfrac{z_2-z_1}{2}\)};
 \foreach \x/\lab/\col in {0/0/amoblue,2.8/{z_1}/amorust,4.5/{j_0-s}/black,10/{z_2}/amoblue,12.8/K/amorust}{
   \fill[\col] (\x,0) circle (2pt);
   \node[below=3pt,text=\col] at (\x,0) {\(\lab\)};
 }
 \draw[thick] (6.4,-.10)--(6.4,.10);
 \node[below=3pt] at (6.4,0) {\(K/2\)};
\end{tikzpicture}
\caption{If \(z_2>K/2\), then \(z_1\le j_0-s\le K/2<z_2\) and \(z_1+z_2=K\).}
\label{fig:near-K-left}
\end{figure}
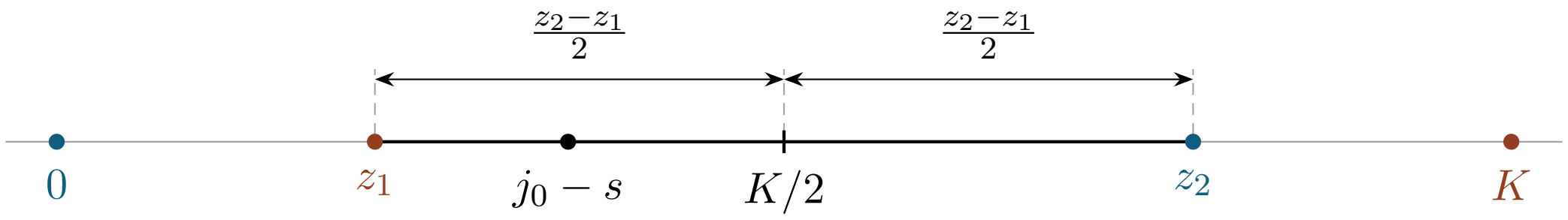

Since \(j_0-s\le K/2\) and \(W(z_2,K)=W(z_1,0)\),
\begin{equation}\label{eq:near-K-reflected-endpoint}
 \frac{e^{-L(z_2-j_0+s)}}{W(z_2,K)}
 \le \frac{e^{-L(j_0-s-z_1)}}{W(z_1,0)}.
\end{equation}
By \eqref{eq:near-K-reflected-endpoint}, the maximum in \eqref{eq:near-K-two-endpoints} is attained at \(z_1\), which gives \eqref{eq:fold-distance}.

Similarly, applying Lemma~\ref{lem:corridor} on \([z_1+2s,z_2+2s]\), we obtain
\begin{equation}\label{eq:near-K-boundary-right}
 |u(j_0+s)|\le e^{\varepsilon K}\max_{z\in\{z_1,z_2\}}
 \frac{e^{-L|j_0-s-z|}}{W(z,0)}.
\end{equation}

\Needspace{10\baselineskip}
Choose \(p\in\{z_1,z_2\}\) attaining the common maximum in \eqref{eq:fold-distance} and \eqref{eq:near-K-boundary-right}.
Recall that \(\ell\in\{K,K-1\}\).
Since \(A^E_{p-K}(\theta+K\alpha)=A^E_{K-p}(\theta+p\alpha)^{-1}\), by \eqref{eq:det-transfer}, \eqref{eq:transfer-upper} and \eqref{eq:near-K-num},
\begin{align}
 |P_{[x_1,\ell-1]}|
 &\le e^{L|j_0-s-p|+\varepsilon K}\|A^E_{K-p}(\theta+p\alpha)\|\notag\\*
 &=e^{L|j_0-s-p|+\varepsilon K}\|A^E_{p-K}(\theta+K\alpha)\|\notag\\*
 &\le \Delta^{-1}e^{L|j_0-s-p|+\varepsilon K}W(p,K)\label{eq:near-K-left-numerator}\\
\shortintertext{and}
 |P_{[\ell+1,x_2]}|
 &\le e^{L|j_0-s-p|+\varepsilon K}\|A^E_{p+2s-K}(\theta+K\alpha)\|\notag\\*
 &\le \Delta^{-1}e^{L|j_0-s-p|+\varepsilon K}W(p+2s,K).\label{eq:near-K-right-numerator}
\end{align}
Since \(W(p,0)=W(p+2s,2s)\), by \eqref{eq:weight-triangle}, \eqref{eq:near-K-green}, \eqref{eq:fold-distance} and \eqref{eq:near-K-boundary-right}--\eqref{eq:near-K-right-numerator},
\begin{align}
 |\rho|\Delta^{4m+3}e^{2Ls-\varepsilon K}\|U(b)\|
 &\le \frac{W(p,K)}{W(p,0)}+\frac{W(p+2s,K)}{W(p+2s,2s)}\notag\\*
 &\le W(0,K)+W(K,2s).\label{eq:near-K-green-bound}
\end{align}

Since \(\#(\mathcal S\cap(0,K])=2m+1\) and \(\#(\mathcal S\cap(K,2s])=2m+3\), by \eqref{eq:delta-gap-growth},
\[
 \frac{W(0,K)}{W(K,2s)}=\frac{1}{(\Delta e^{L(q_n-k)})^2}\le1.
\]
Thus by \eqref{eq:near-K-green-bound},
\begin{align}
 |\rho|\|U(b)\|
 &\le \frac{e^{\varepsilon K}W(K,2s)}{\Delta^{4m+3}e^{2Ls}}\notag\\*
 &=\Delta^{-2m}e^{-LK+\varepsilon K}.\label{eq:near-K-divided}
\end{align}

If \(m\ge1\), then \(q_n\le K<q_{n+1}\) and \(K|h|\le q_n\Delta\le1/4\).
By \eqref{eq:joint-exponent} and \eqref{eq:ar-sum} with \(N=K\),
\[
 \begin{aligned}
 e^{-(R+\varepsilon)K}\le C_K^+
 &\le e^{\varepsilon K}D_K\prod_{j=1}^m D_{jq_n}D_{K-jq_n}\\
 &=e^{\varepsilon K}|\rho|\prod_{j=1}^m |jh|\,|\rho-jh|
 \le e^{\varepsilon K}|\rho|\Delta^{2m}.
 \end{aligned}
\]
If \(m=0\), by \eqref{eq:delta} and \(\delta\le R\), \(|\rho|=D_K\ge e^{-(R+\varepsilon)K}\).
In both cases, we obtain
\begin{equation}\label{eq:near-K-product-lower}
 |\rho|\Delta^{2m}\ge e^{-(R+\varepsilon)K}.
\end{equation}
By \eqref{eq:near-K-divided} and \eqref{eq:near-K-product-lower}, we obtain \eqref{eq:near-K-site} for \(j_0\in I_2\).

Assume \(j_0\in I_1\). Then \(b=0\). By the same argument as in \eqref{eq:near-K-divided},
\[
 \|U(0)\|\le\frac{e^{-LK+\varepsilon K}}{|\rho|\Delta^{2m}}
 \le e^{-(L-R-\varepsilon)K}<1.
\]
This contradicts \(u(0)=1\). Thus \(j_0\in I_2\), which completes the proof.
\end{proof}

\subsection{Decay on the remaining sites}\label{sec:resonant-cases}

\begin{proposition}\label{prop:samples}
Suppose \(\beta_n-a_n\ge c\) for some fixed \(c>0\). Then for all \(\ell\) with
\begin{equation}\label{eq:sample-site}
 \frac{q_n}{2}<|\ell|\le e^{(\beta_n-a_n-c/2)q_n},
\end{equation}
we have
\[
 \|U(\ell)\|\le e^{-(L-R-\varepsilon)|\ell|}.
\]
\end{proposition}

\begin{proof}
Since \(\beta_n\ge c\), by \eqref{eq:cf-approx} and \eqref{eq:scale-beta}, \(q_{n+1}\ge 8q_n\).
Let \(J=\lfloor|\ell|/q_n\rfloor+1\). By \eqref{eq:sample-site}, \(Jq_n\le|\ell|+q_n<3|\ell|\) and
\begin{equation}\label{eq:far-sample-phase-window}
 8Jq_n|h|\le 24|\ell||h|\le 24e^{-(a_n+c/2)q_n}\le |t|/2.
\end{equation}
By \eqref{eq:joint-exponent}, \eqref{eq:two-phase-errors} and \eqref{eq:ar-sum} with \(N=q_n\),
\[
 e^{-(R+\varepsilon)q_n}\le C_{q_n}^+
 \le e^{\varepsilon q_n}|h|D_k\le e^{-(\beta_n+a_n-\varepsilon)q_n}.
\]
Thus \(a_n+\beta_n\le R+\varepsilon\) and
\begin{equation}\label{eq:far-rates}
 L-2a_n\ge L-a_n-\beta_n+c\ge L-R+c-\varepsilon.
\end{equation}

Let \(p\in q_n\Z\) with \(|p|\le4Jq_n\).
By \eqref{eq:lattice-frequency}, \eqref{eq:lattice-phases} and \eqref{eq:far-sample-phase-window},
\[
 \norm{p\alpha}_{\R/\Z}\le 4J|h|\le e^{-(a_n+c/2)q_n}\quad\text{and}\quad
 D_{p+k}\le 2e^{-a_nq_n}.
\]
By \eqref{eq:fixed-cell} at phase \(\theta+p\alpha\) and \eqref{eq:far-rates},
\begin{equation}\label{eq:sample-cell-den}
 |P_{[p+1,p+q_n-1]}|=|P_{[1,q_n-1]}(\theta+p\alpha)|
 \ge e^{(L-a_n-\varepsilon)q_n}.
\end{equation}

For \(0\le x\le q_n\), put
\[
 f(x)=\max\{(L-\delta)x,Lx-a_nq_n\}.
\]
We claim that for \(0\le x<q_n\),
\begin{equation}\label{eq:sample-short-num}
 \max\{|P_{[p+x+1,p+q_n-1]}|,|P_{[p+1,p+q_n-x-1]}|\}
 \le e^{(L-a_n+\varepsilon)q_n-f(x)}.
\end{equation}
For either interval \([x_1,x_2]\) in \eqref{eq:sample-short-num}, by \eqref{eq:transfer-upper},
\[
 |P_{[x_1,x_2]}|\le e^{L(q_n-x)+\varepsilon q_n}.
\]
If \(x\ge d\), by \eqref{eq:spacing}, \(a_nq_n\le\delta d+\varepsilon q_n\le\delta x+\varepsilon q_n\), which gives \eqref{eq:sample-short-num}.
If \(x<d\), then \(p+k\in[x_1,x_2]\). By \eqref{eq:num-reflected-local} at \(p+k\) and \eqref{eq:spacing},
\[
 \begin{aligned}
 |P_{[x_1,x_2]}|
 &\le e^{\varepsilon q_n}\big(e^{L(q_n-d)}+D_{p+k}e^{L(q_n-x)}\big)\\
 &\le e^{(L-a_n+\varepsilon)q_n-(L-\delta)x},
 \end{aligned}
\]
since \(Ld-a_nq_n\ge (L-\delta)d-\varepsilon q_n\ge (L-\delta)x-\varepsilon q_n\).
Together with \eqref{eq:transfer-upper}, this gives \eqref{eq:sample-short-num}.

By \eqref{eq:green-formula} on \([p+1,p+q_n-1]\), \eqref{eq:sample-cell-den} and \eqref{eq:sample-short-num}, we obtain for all \(x\in[0,q_n]\),
\begin{equation}\label{eq:sample-exterior}
 |u(p+x)|\le e^{\varepsilon q_n}\big(
 e^{-f(x)}|u(p)|+e^{-f(q_n-x)}|u(p+q_n)|\big).
\end{equation}

\Needspace{7\baselineskip}
Fix \(1\le |j|\le 3J\). Take
\begin{align*}
 I_1&=[-\lfloor q_n/2\rfloor,\lceil q_n/2\rceil-1]\cap\Z\\*
\shortintertext{and}
 I_2&=jq_n+I_1.
\end{align*}
Then \(I_1\cap I_2=\varnothing\) and \(\#(I_1\cup I_2)=2q_n\).
Let \(\theta_r=\theta+r\alpha\), \(r\in I_1\cup I_2\).

For fixed \(r\in I_1\cup I_2\), among \(r'\in(I_1\cup I_2)\setminus\{r\}\) there is exactly one
with \(r-r'\in q_n\Z\) and at most two with \(r+r'\in k+q_n\Z\).
By \eqref{eq:far-sample-phase-window}, \(|(r\pm r')h|\le(2|j|+1)q_n|h|\le |t|/2\).
By \eqref{eq:lattice-frequency} and \eqref{eq:lattice-phases},
\begin{alignat*}{2}
 \|\theta_r-\theta_{r'}\|_{\R/\Z}&=|jh|, &\qquad r-r'&=\pm jq_n,\\
\shortintertext{and}
 \|\theta_r+\theta_{r'}\|_{\R/\Z}&=\frac{|t+(r+r')h|}{q_n}\ge\frac{|t|}{2q_n},
 & r+r'&\in k+q_n\Z.
\end{alignat*}
By \eqref{eq:frequency-off-residue} and \eqref{eq:phase-off-residue}, all other divisors are at least \(1/(4q_n)\).
By \eqref{eq:lagrange-weight}, \eqref{eq:sine-regular} and \eqref{eq:sine-block-upper}, we obtain
\begin{align}
 \operatorname{Lag}_r
 &\le-\ln|jh|-2\ln|t|+\varepsilon q_n\notag\\*
 &=-\ln|jh|+2a_nq_n+\varepsilon q_n,\label{eq:sample-lagrange}
\end{align}
where the equality follows from \eqref{eq:scale-phase}.
By \eqref{eq:lagrange-det} and \eqref{eq:sample-lagrange}, there exists \(j_0\in I_1\cup I_2\) such that
for \([x_1,x_2]=[j_0-q_n+1,j_0+q_n-1]\),
\begin{equation}\label{eq:sample-long-lower}
 |P_{[x_1,x_2]}|\ge |jh|e^{2(L-a_n)q_n-\varepsilon q_n}.
\end{equation}

Assume \(j_0\in I_2\). Put \(b=jq_n\) and \(\xi=|j_0-b|\le q_n/2\).
First suppose \(j_0=b+\xi\).
Then \(x_1-1=b-q_n+\xi\) and \(x_2+1=b+q_n+\xi\) (Figure~\ref{fig:sample-intervals}).
By \eqref{eq:green-formula} at \(b\) and \eqref{eq:sample-long-lower},
\begin{equation}\label{eq:sample-green}
 \begin{aligned}
 |jh|e^{2(L-a_n)q_n-\varepsilon q_n}|u(b)|
 &\le |P_{[x_1,b-1]}|\,|u(b+q_n+\xi)|\\
 &\quad+|P_{[b+1,x_2]}|\,|u(b-q_n+\xi)|.
 \end{aligned}
\end{equation}

\begin{figure}[htbp]
\centering
\begin{tikzpicture}[x=1cm,y=.8cm,font=\small,>=Stealth]
 \draw[gray!75] (-4.45,0)--(8.45,0);
 \draw[amorust!30,line width=4pt] (2.05,0)--(3.23,0);
 \draw[amoblue!30,line width=4pt] (3.35,0)--(4.53,0);
 \foreach \x/\site in {-4/{b-q_n},0/b,4/{b+q_n},8/{b+2q_n}}{
   \fill[amoblue] (\x,0) circle (2pt);
   \node[below=3pt,text=amoblue] at (\x,0) {\(\site\)};
 }
 \fill[amorust] (2.7,0) circle (2pt);
 \node[below=3pt,text=amorust] at (2.7,0) {\(b+k\)};
 \foreach \x/\site in {-2.5/{x_1-1},1.5/{j_0},5.5/{x_2+1}}{
   \draw (\x,-.10)--(\x,.10);
   \node[below=3pt] at (\x,0) {\(\site\)};
 }
 \draw[thick,|-|] (-2.38,.65)--(-.12,.65) node[midway,above]{\(P_{[x_1,b-1]}\)};
 \draw[thick,|-|] (.12,.65)--(5.38,.65) node[midway,above]{\(P_{[b+1,x_2]}\)};
 \foreach \x in {-4,0,4}
   \draw[<->] (\x,-1.06)--(\x+1.5,-1.06) node[midway,below]{\(\xi\)};
\end{tikzpicture}
\caption{The two numerators in \eqref{eq:sample-green}. We apply \eqref{eq:resonant-centered-num} on the shaded intervals.}
\label{fig:sample-intervals}
\end{figure}
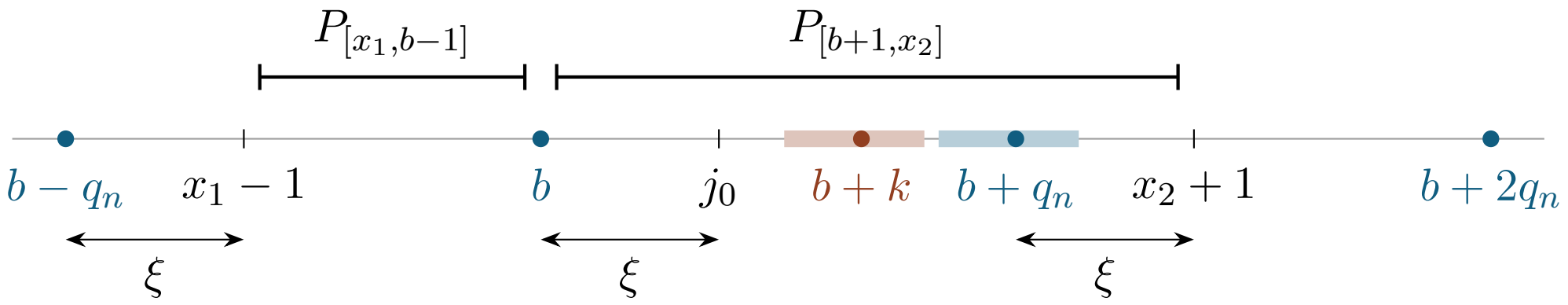

By \eqref{eq:sample-short-num} with \(p=b-q_n\) and \(x=\xi\),
\begin{equation}\label{eq:sample-left-numerator}
 |P_{[x_1,b-1]}|\le e^{(L-a_n+\varepsilon)q_n-f(\xi)}.
\end{equation}
To estimate \(P_{[b+1,x_2]}\), take \(r=\lfloor d/2\rfloor\).
By \eqref{eq:lattice-frequency}, \eqref{eq:lattice-phases}, \eqref{eq:spacing} and \eqref{eq:far-sample-phase-window},
\[
 e^{-Ld}+D_{b+k}+D_{b+q_n}\le e^{-(a_n-\varepsilon)q_n}.
\]
Since \(2r\le d\), the intervals
\[
 [b+k-r,b+k+r-1]\quad\text{and}\quad
 [b+q_n-\min(r,\xi),b+q_n+\min(r,\xi)-1]
\]
are disjoint and contained in \([b+1,x_2]\).
By Lemma~\ref{lem:resonant-centered-transfer} on these intervals and \eqref{eq:transfer-upper} on the remaining intervals,
\begin{align}
 |P_{[b+1,x_2]}|
 &\le e^{L(q_n+\xi)+\varepsilon q_n}
 (e^{-Ld}+D_{b+k})(e^{-Ld}+e^{-2L\xi}+D_{b+q_n})\notag\\*
 &\le e^{(L-a_n+\varepsilon)q_n}\big(e^{-L\xi}+e^{L\xi-a_nq_n}\big)\notag\\*
 &\le e^{(L-a_n+\varepsilon)q_n+f(\xi)}.\label{eq:sample-right-numerator}
\end{align}

By \eqref{eq:sample-green}, \eqref{eq:sample-left-numerator} and \eqref{eq:sample-right-numerator},
\begin{equation}\label{eq:sample-boundary-products}
 |jh|e^{(L-a_n-\varepsilon)q_n}|u(b)|
 \le e^{-f(\xi)}|u(b+q_n+\xi)|+e^{f(\xi)}|u(b-q_n+\xi)|.
\end{equation}
Since \(\xi\le q_n/2\), \(f(\xi)\le f(q_n-\xi)\) and \(f(\xi)+f(q_n-\xi)\ge(L-\delta)q_n\).
By \eqref{eq:sample-boundary-products} and \eqref{eq:sample-exterior} at \(b+q_n+\xi\) and \(b-q_n+\xi\), we obtain
\begin{equation}\label{eq:sample-before-absorption}
 \begin{aligned}
 |jh|e^{(L-a_n-\varepsilon)q_n}|u(b)|
 &\le |u(b)|+|u(b-q_n)|+|u(b+q_n)|\\
 &\quad+e^{-(L-\delta)q_n}|u(b+2q_n)|.
 \end{aligned}
\end{equation}

If \(j_0<b\), then \(j_0=b-\xi\) and \(-j_0=-b+\xi\).
By \eqref{eq:num-reflection} and \eqref{eq:sample-long-lower},
\[
 |P_{[-x_2,-x_1]}(-\theta)|=|P_{[x_1,x_2]}(\theta)|
 \ge |jh|e^{2(L-a_n)q_n-\varepsilon q_n}.
\]
For the phase \(-\theta\), take \(-t\) and \(q_n-k\) in \eqref{eq:scale-phase} and \eqref{eq:phase-residue-data}.
Then \(a_n\) and \(d\) are unchanged.
Since \(H_{-\theta}u(-\cdot)=Eu(-\cdot)\), applying the same argument to \(u(-\cdot)\) at \(-b\)
on \([-x_2,-x_1]\), we obtain
\begin{equation}\label{eq:sample-before-absorption-reflected}
 \begin{aligned}
 |jh|e^{(L-a_n-\varepsilon)q_n}|u(b)|
 &\le |u(b)|+|u(b-q_n)|+|u(b+q_n)|\\
 &\quad+e^{-(L-\delta)q_n}|u(b-2q_n)|.
 \end{aligned}
\end{equation}

By \eqref{eq:far-rates},
\begin{equation}\label{eq:sample-growth-factor}
 |jh|e^{(L-a_n-\varepsilon)q_n}\ge e^{(L-a_n-\beta_n-\varepsilon)q_n}
 \ge e^{(L-R-\varepsilon)q_n}>2.
\end{equation}
By \eqref{eq:sample-growth-factor}, we absorb \(|u(b)|\) in \eqref{eq:sample-before-absorption} and \eqref{eq:sample-before-absorption-reflected}.
Since \(\delta\le R\), in both cases we obtain
\begin{equation}\label{eq:sample-row}
 |u(jq_n)|\le\sum_{1\le|\nu|\le2}e^{-|\nu|(L-R-\varepsilon)q_n}|u((j+\nu)q_n)|.
\end{equation}

Assume \(j_0\in I_1\). By the same argument with \(b=0\), \eqref{eq:normalized-growth} and \eqref{eq:sample-before-absorption}--\eqref{eq:sample-growth-factor} give
\[
 e^{(L-R-\varepsilon)q_n}|u(0)|\le C(1+q_n),
\]
contrary to \(u(0)=1\). Thus \eqref{eq:sample-row} holds for \(1\le |j|\le3J\).

For \(1\le |j|\le J\), iterate \eqref{eq:sample-row} \(|j|\) times or stop at \(0\).
By \eqref{eq:normalized-growth}, we obtain
\begin{equation}\label{eq:sample-decay}
 |u(jq_n)|\le e^{-(L-R-\varepsilon)|j|q_n}.
\end{equation}
By \eqref{eq:sample-decay} at the multiples of \(q_n\) and \eqref{eq:sample-exterior} at the remaining sites, we obtain
\[
 \|U(\ell)\|\le e^{-(L-R-\varepsilon)|\ell|}.\qedhere
\]
\end{proof}

\Needspace{8\baselineskip}
For \(y>0\) sufficiently large, choose \(n\) with \(q_n/2<y\le q_{n+1}/2\).

\begin{lemma}\label{lem:small-frequency}
For every \(0<\gamma<L-\delta\), there exists \(c_1>0\) such that
\[
 |u(y)|\le e^{-(L-\delta-\gamma)y}\quad\text{if }\beta_n\le c_1.
\]
\end{lemma}

\begin{lemma}\label{lem:large-site}
For every \(0<\gamma<L-\delta\), there exists \(\tau>0\) such that
\[
 |u(y)|\le e^{-(L-\delta-\gamma)y}\quad\text{if }y>q_{n+1}^{1-\tau}.
\]
\end{lemma}

In Lemmas~\ref{lem:small-frequency} and~\ref{lem:large-site}, the decay rates approach \(L-\delta\) as \(c_1\) and \(\tau\)  tend to zero. The proofs are straightforward adaptations of the arguments in~\cite{JL18,JL24}, with a slight simplification afforded by the uniform estimate in Lemma~3.2.

\begin{proof}[\normalfont\bfseries Proof of Theorem~\ref{th:main}\textup{(iii)}]
Without loss of generality, we consider \(y>0\) and prove that \(|u(y)|\) decays exponentially.
Choose \(n\) such that \(q_n/2<y\le q_{n+1}/2\).
By Lemmas~\ref{lem:small-frequency} and~\ref{lem:large-site}, it suffices to consider
\begin{equation}\label{eq:loc-window}
 \beta_n>c_1\quad\text{and}\quad \frac{q_n}{2}<y\le q_{n+1}^{1-\tau}.
\end{equation}
We give the proof for \(K>0\). For \(K<0\), we apply Proposition~\ref{prop:close} to \(u(-\cdot)\) at \(-K\) and argue similarly.

Fix \(0<\gamma<L-R\) and choose \(\sigma>0\) sufficiently small depending on \(\gamma\).
If \(y\le e^{(\beta_n-a_n-\sigma)q_n}\), then \(\beta_n-a_n\ge\sigma\) and Proposition~\ref{prop:samples} with \(c=\sigma\) gives
\(\|U(y)\|\le e^{-(L-R-\varepsilon)y}\).

We only need to consider \(y>e^{(\beta_n-a_n-\sigma)q_n}=e^{-\sigma q_n}|t/h|\).
By \eqref{eq:spacing} and \(\delta\le R\),
\begin{equation}\label{eq:localization-scale}
 y|h|\ge e^{-\sigma q_n}\max\{|t|,|h|\}\ge e^{-Rd-(\sigma+\varepsilon)q_n}.
\end{equation}
By \eqref{eq:cf-approx} and \eqref{eq:loc-window},
\begin{equation}\label{eq:localization-scale-upper}
 y|h|\le q_{n+1}^{1-\tau}|h|\le |h|^\tau\le e^{-\tau c_1q_n}.
\end{equation}
By \eqref{eq:localization-scale}, \eqref{eq:localization-scale-upper} and \(R<L\), we obtain
\begin{align}
 d&\ge\frac{\tau c_1}{2L}q_n\label{eq:localization-spacing}\\
\shortintertext{and}
 \max\{|t|,|h|\}&\le e^{\sigma q_n}y|h|\le e^{-(\tau c_1-\sigma)q_n}.\label{eq:localization-max}
\end{align}

Recall that \(K=mq_n+k\). By \eqref{eq:K-upper} and \eqref{eq:localization-max},
\begin{equation}\label{eq:localization-delta}
 \begin{aligned}
 \Delta=(m+1)|h|&=\frac{K+q_n-k}{q_n}|h|\le\frac{|t|}{q_n}+\frac32|h|\\
 &\le 2\max\{|t|,|h|\}\le e^{-\tau c_1q_n/2}.
 \end{aligned}
\end{equation}
By \eqref{eq:localization-delta} and Proposition~\ref{prop:close}, \(\|U(K)\|\le e^{-(L-R-\varepsilon)K}\).
For \(b\in\{0,K\}\), by \eqref{eq:normalized-growth} and \eqref{eq:transfer-upper},
\begin{equation}\label{eq:localization-at-z}
 \|U(z)\|\le Ce^{(L+\varepsilon)|z-b|-\gamma b}
 \le e^{-\gamma z+\varepsilon y},\qquad |z-b|\le\varepsilon y.
\end{equation}

By \eqref{eq:normalized-growth}, choose \(z\in\mathcal S\) such that
\begin{equation}\label{eq:localization-maximizer}
 e^{-\gamma|y-z|}\|U(z)\|=\max_{w\in\mathcal S}e^{-\gamma|y-w|}\|U(w)\|.
\end{equation}
By \eqref{eq:loc-window} and \eqref{eq:localization-spacing}, we can apply Lemma~\ref{lem:corridor} at \(y\). By \eqref{eq:localization-maximizer},
\begin{equation}\label{eq:comparison-bound}
 \|U(y)\|\le e^{-\gamma|y-z|+\varepsilon q_n}\|U(z)\|.
\end{equation}
If \(|y-z|\ge y\), by \eqref{eq:normalized-growth} and \eqref{eq:comparison-bound}, \(\|U(y)\|\le e^{-(\gamma-\varepsilon)y}\).

Assume \(0<z<2y\). Write \(z=b+jq_n\) with \(b\in\{0,K\}\).
To apply \eqref{eq:localization-at-z}, it suffices to prove \(|z-b|\le\varepsilon y\).

Suppose \(|z-b|>\varepsilon y\). Then \(|j|>\varepsilon y/q_n\).
Since \(0<z<2y\) and \(K<(m+1)q_n\), by \eqref{eq:localization-scale-upper} and \eqref{eq:localization-delta},
\[
 |jh|=\frac{|z-b|}{q_n}|h|\le\frac{2y|h|}{q_n}+\Delta<\frac14.
\]
By \eqref{eq:lattice-frequency}, \eqref{eq:rho-bound} and \eqref{eq:phase-at-K-translates},
\[
 D_z=\begin{cases}
 |jh|,&b=0,\\
 |\rho+jh|\ge |jh|-|h|/2,&b=K.
 \end{cases}
\]
Thus in both cases, by \eqref{eq:localization-scale},
\[
 D_z\ge\frac{|jh|}{2}\ge\frac{\varepsilon y|h|}{2q_n}\ge e^{-Rd-2\sigma q_n}.
\]
By \eqref{eq:localization-spacing}, \((L-R-\gamma)d\ge3\sigma q_n\) for sufficiently small \(\sigma\). Hence
\begin{equation}\label{eq:localization-divisor}
 D_z e^{(L-\gamma)d}\ge e^{(L-R-\gamma)d-2\sigma q_n}\ge e^{\sigma q_n}.
\end{equation}

By \eqref{eq:localization-maximizer}, for \(w\in\mathcal S\),
\begin{equation}\label{eq:localization-ratio}
 \frac{\|U(w)\|}{\|U(z)\|}\le e^{\gamma(|y-w|-|y-z|)}\le e^{\gamma|w-z|}.
\end{equation}
By \eqref{eq:loc-window} and \eqref{eq:localization-divisor}, \(z+q_n\le4y\le q_{n+1}/8\) and \(D_z e^{Ld}\ge e^{\sigma q_n}\).
Applying \eqref{eq:resonant-divisor-row} at \(z\) and using \eqref{eq:localization-ratio}, we obtain
\[
 \begin{aligned}
 D_z&\le e^{\varepsilon q_n}\sum_{\substack{w\in\mathcal S\\0<|w-z|\le q_n}}
 e^{-L|w-z|}\frac{\|U(w)\|}{\|U(z)\|}\\
 &\le e^{\varepsilon q_n}\sum_{\substack{w\in\mathcal S\\0<|w-z|\le q_n}}
 e^{-(L-\gamma)|w-z|}\le 4e^{-(L-\gamma)d+\varepsilon q_n}.
 \end{aligned}
\]
This contradicts \eqref{eq:localization-divisor}. Thus \(|z-b|\le\varepsilon y\).

By \eqref{eq:localization-at-z} and \eqref{eq:comparison-bound},
\[
 \|U(y)\|\le e^{-\gamma(|y-z|+z)+\varepsilon y}\le e^{-(\gamma-\varepsilon)y}.
\]
Since \(\gamma<L-R\) is arbitrary, \(\|U(y)\|\le e^{-(L-R-\varepsilon)y}\) under \eqref{eq:loc-window}.
\end{proof}

\section{Arithmetic for \texorpdfstring{\(L<R\)}{L below R}}\label{sec:arithmetic}

Assume \(0<L<R\) and \(\beta,\delta\le L\). Fix \(0<2\gamma<R-L\).
Since \(C_N^-(\alpha,\theta)=C_N^+(\alpha,-\theta)\), without loss of generality assume that
\begin{equation}\label{eq:excess}
 -\ln C_N^+>(L+2\gamma)N
\end{equation}
for infinitely many \(N\). Choose \(n\) with \(q_n\le N<q_{n+1}\) and put \(m=\lfloor N/q_n\rfloor\).

\begin{lemma}\label{lem:arith}
For \(N\) sufficiently large satisfying \eqref{eq:excess}, we have the following.

\textup{(I)} If \(2N|h|\le |t|\), then
\begin{align}
 a_n+\beta_n&\ge L+2\gamma-\varepsilon\label{eq:ar-exponent-sum}\\
\shortintertext{and}
 \beta_n-a_n&\ge 2\gamma-\varepsilon.\label{eq:ar-exponent-gap}
\end{align}

\textup{(II)} If \(2N|h|>|t|\), then \(K=m_Kq_n+k\le N\) with \(m_K\ge1\),
\begin{equation}\label{eq:ar-exponent-min}
 \min(a_n,\beta_n)\ge c>0
\end{equation}
and
\begin{equation}\label{eq:midpoint-error}
 |\rho|^{1/2}e^{LK/2-m_K\min(a_n,\beta_n)q_n}\le e^{-\gamma K/2}.
\end{equation}
\end{lemma}

\begin{proof}
By \eqref{eq:product-rank-bound}, \eqref{eq:excess} and \(\delta\le L\),
\begin{equation}\label{eq:product-excess}
 (2\gamma-\varepsilon)N\le C(m+1)\ln\frac{1}{(m+1)|h|}.
\end{equation}
By \eqref{eq:product-excess},
\begin{equation}\label{eq:product-window}
 \ln\frac{1}{(m+1)|h|}\ge\frac{(2\gamma-\varepsilon)N}{C(m+1)}\ge cq_n.
\end{equation}
By \eqref{eq:product-window},
\begin{equation}\label{eq:ar-small-shift}
 N|h|\le q_n(m+1)|h|\le q_ne^{-cq_n}<\frac14.
\end{equation}
By \eqref{eq:ar-sum}, \eqref{eq:excess} and \eqref{eq:ar-small-shift},
\begin{equation}\label{eq:ar-lower}
 (L+2\gamma)N\le\sum_{z\in\mathcal S\cap[1,N]}\ln\frac{1}{D_z}+\varepsilon N.
\end{equation}
By \eqref{eq:lattice-frequency}, \eqref{eq:lattice-phases}, \eqref{eq:resonant-divisor} and \eqref{eq:ar-small-shift} (Figure~\ref{fig:arithmetic-residues}),
\begin{equation}\label{eq:ar-divisors}
 D_z=\begin{cases}
 j|h|,&z=jq_n,\\
 |t+zh|/q_n,&z=jq_n+k,
 \end{cases}\qquad z\in\mathcal S\cap[1,N].
\end{equation}

\begin{figure}[htbp]
\centering
\begin{tikzpicture}[x=1cm,y=.7cm,font=\small]
 \node[anchor=east] at (-0.25,0.8) {\(j\alpha\)};
 \node[anchor=east] at (-0.25,0) {\(2\theta+j\alpha\)};
 \draw[gray] (0,0.8)--(9.1,0.8) (0,0)--(9.1,0);
 \foreach \x in {0,3.4,6.8}
   \draw[gray!65,densely dashed] (\x,-0.25)--(\x,1.05);
 \draw[thick] (9.1,-0.15)--(9.1,0.95);
 \foreach \x/\lab in {0/0,3.4/q_n,6.8/2q_n}{
   \fill[amoblue] (\x,0.8) circle (2pt);
   \node[above=2pt,text=amoblue] at (\x,0.8) {\(\lab\)};
 }
 \foreach \x/\lab in {1.3/k,4.7/q_n+k,8.1/2q_n+k}{
   \fill[amorust] (\x,0) circle (2pt);
   \node[below=2pt,text=amorust] at (\x,0) {\(\lab\)};
 }
 \node[above=2pt] at (9.1,0.8) {\(N\)};
\end{tikzpicture}
\caption{The sites \(jq_n\) are blue and the sites \(jq_n+k\) are brown.}
\label{fig:arithmetic-residues}
\end{figure}
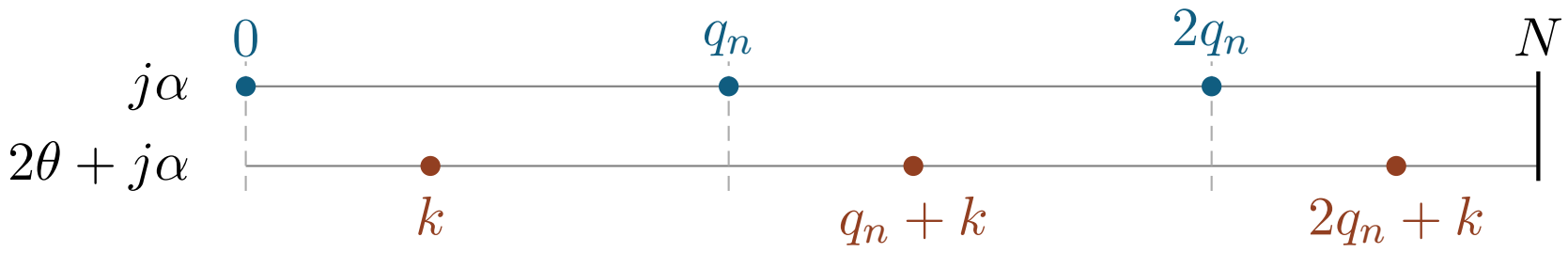

\Needspace{10\baselineskip}
\noindent\textbf{Case I.} \(2N|h|\le |t|\).
Then \(a_n<\beta_n\). By \eqref{eq:spacing} and \(\delta\le L\),
\begin{equation}\label{eq:ar-phase-length}
 a_nq_n\le Ld+\varepsilon q_n.
\end{equation}
For \(1\le z\le N\), \(|t+zh|\ge |t|/2\). By \eqref{eq:ar-divisors},
\begin{align}
 D_{jq_n}&\ge |h|=e^{-\beta_nq_n},\qquad 1\le j\le m,\label{eq:ar-freq-lower}\\
\shortintertext{and}
 D_{jq_n+k}&\ge\frac{|t|}{2q_n}\ge e^{-(a_n+\varepsilon)q_n},
 \qquad 0\le j\le m,\quad jq_n+k\le N.\label{eq:ar-phase-lower}
\end{align}
There are \(m\) sites of each type in \([1,mq_n]\).
If \(mq_n+k\le N\), by \eqref{eq:ar-phase-length}, \eqref{eq:ar-phase-lower} and \(d\le k\),
\[
 \ln\frac1{D_{mq_n+k}}\le a_nq_n+\varepsilon q_n
 \le L(N-mq_n)+\varepsilon q_n.
\]
Thus by \eqref{eq:ar-lower}, \eqref{eq:ar-freq-lower} and \eqref{eq:ar-phase-lower},
\begin{equation}\label{eq:case-one-product}
 \begin{aligned}
 (L+2\gamma)N&\le (a_n+\beta_n)mq_n+L(N-mq_n)+\varepsilon N\\
 &=LN+(a_n+\beta_n-L)mq_n+\varepsilon N.
 \end{aligned}
\end{equation}
By \eqref{eq:case-one-product} and \(mq_n\le N\), we obtain \eqref{eq:ar-exponent-sum}.
Since \(2d\le q_n\), by \eqref{eq:ar-exponent-sum} and \eqref{eq:ar-phase-length},
\[
 \beta_n-a_n=(a_n+\beta_n)-2a_n\ge 2\gamma-\varepsilon.
\]

\smallskip
\noindent\textbf{Case II.} \(2N|h|>|t|\).

In this case, we have
\begin{equation}\label{eq:ar-t-bound}
 |t|<2N|h|\le 2(m+1)q_n|h|.
\end{equation}
By \eqref{eq:scale-beta}, \eqref{eq:scale-phase} and \eqref{eq:ar-t-bound},
\[
 e^{-\min(a_n,\beta_n)q_n}=\max\{|t|,|h|\}\le 2(m+1)q_n|h|.
\]
Taking logarithms, we obtain
\begin{equation}\label{eq:window-phase-comparison}
 \ln\frac1{(m+1)|h|}\le\min(a_n,\beta_n)q_n+\ln(2q_n).
\end{equation}
By \eqref{eq:product-window} and \eqref{eq:window-phase-comparison}, we obtain \eqref{eq:ar-exponent-min}.

For \(p\ge1\) with \(K\pm pq_n\in[1,N]\), by \eqref{eq:rho-at-K}, \eqref{eq:rho-bound} and \eqref{eq:ar-divisors},
\begin{equation}\label{eq:ar-other-phase}
 D_{K\pm pq_n}=|\rho\pm ph|\ge\frac{p|h|}{2}.
\end{equation}
We claim that for any \(J\subset(\mathcal S\cap[1,N])\setminus\{K\}\),
\begin{equation}\label{eq:ar-site-charge}
 \sum_{z\in J}\ln\frac1{D_z}\le \#J\min(a_n,\beta_n)q_n+\varepsilon N.
\end{equation}
Indeed, each \(z\in J\) is of the form \(pq_n\), \(K-pq_n\) or \(K+pq_n\) for some \(p\ge1\).
We have \(\#J\le\#(\mathcal S\cap[1,N])\le 2m+1\).
By \eqref{eq:ar-divisors} and \eqref{eq:ar-other-phase}, \(D_z\ge p|h|/2\).
Since each \(p\) occurs at most three times,
\[
 \sum_{z\in J}\ln\frac{(m+1)|h|}{D_z}
 \le \#J\ln2+3\sum_{p=1}^{m+1}\ln\frac{m+1}{p}\le C(m+1),
\]
where we used \((m+1)!\ge((m+1)/e)^{m+1}\) as in \eqref{eq:sine-ranked-tail}.
By \eqref{eq:window-phase-comparison}, we obtain \eqref{eq:ar-site-charge}.

For \(b\in\mathcal S\cap[0,N]\), suppose \(K\notin(b,N]\).
Since \(d\,\#(\mathcal S\cap(b,N])\le N-b\), by \eqref{eq:spacing}, \eqref{eq:ar-site-charge} and \(\delta\le L\),
\begin{equation}\label{eq:ar-tail}
 \sum_{z\in\mathcal S\cap(b,N]}\ln\frac1{D_z}\le L(N-b)+\varepsilon N.
\end{equation}
If \(K\notin[1,N]\), \eqref{eq:ar-tail} with \(b=0\) contradicts \eqref{eq:ar-lower}.
Thus \(1\le K\le N\). Write \(K=m_Kq_n+k\).

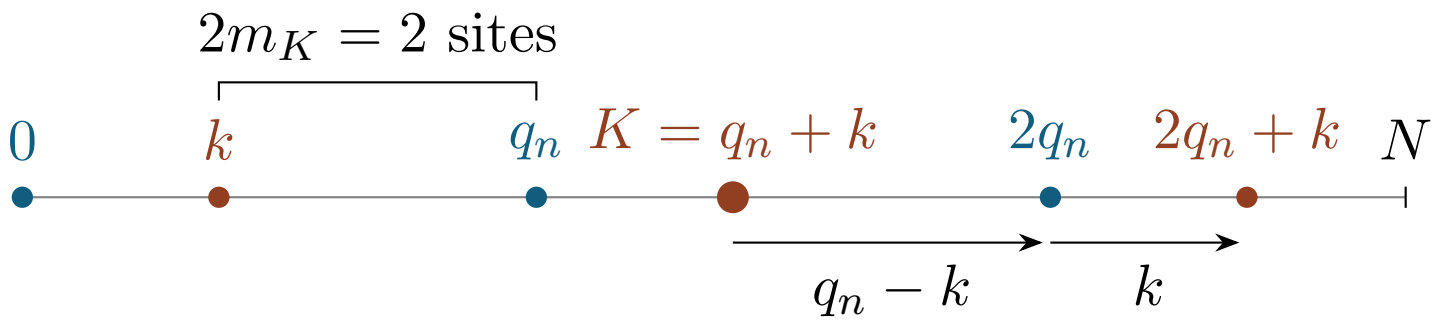
\begin{figure}[htbp]
\centering
\begin{tikzpicture}[x=1cm,y=1cm,font=\small]
 \draw[gray] (0,0)--(9.15,0);
 \draw (9.15,-.07)--(9.15,.07);
 \node[above=3pt] at (9.15,0) {\(N\)};
 \foreach \x/\lab/\sitecolor in {0/0/amoblue,1.3/k/amorust,3.4/q_n/amoblue,6.8/2q_n/amoblue,8.1/{2q_n+k}/amorust}{
   \fill[\sitecolor] (\x,0) circle (2pt);
   \node[above=3pt,text=\sitecolor] at (\x,0) {\(\lab\)};
 }
 \fill[amorust] (4.7,0) circle (3pt);
 \node[above=3pt,text=amorust] at (4.7,0) {\(K=q_n+k\)};
 \draw (1.3,0.64)--(1.3,0.76)--(3.4,0.76)--(3.4,0.64);
 \node[above] at (2.35,0.76) {\(2m_K=2\) sites};
 \draw[-{Stealth[length=1.6mm]}] (4.7,-0.3)--(6.75,-0.3);
 \draw[-{Stealth[length=1.6mm]}] (6.8,-0.3)--(8.05,-0.3);
 \node[below] at (5.75,-0.3) {\(q_n-k\)};
 \node[below] at (7.45,-0.3) {\(k\)};
\end{tikzpicture}
\caption{For \(K=q_n+k\), the two resonant sites in \((0,K)\) are \(k,q_n\).}
\label{fig:arithmetic-charges}
\end{figure}

We have \(D_K=|\rho|\) and \(\#(\mathcal S\cap(0,K))=2m_K\) (Figure~\ref{fig:arithmetic-charges}).
Applying \eqref{eq:ar-site-charge} to \(J=\mathcal S\cap(0,K)\) and \eqref{eq:ar-tail} with \(b=K\), we obtain from \eqref{eq:ar-lower}
\begin{equation}\label{eq:ar-split-at-K}
 (L+2\gamma)N\le 2m_K\min(a_n,\beta_n)q_n-\ln|\rho|+L(N-K)+\varepsilon N.
\end{equation}
If \(m_K=0\), by \eqref{eq:delta}, \eqref{eq:ar-split-at-K}, \(\delta\le L\) and \(K\le N\),
\[
 (L+2\gamma)N\le-\ln|\rho|+L(N-K)+\varepsilon N\le LN+\varepsilon N,
\]
a contradiction. Thus \(m_K\ge1\). By \eqref{eq:ar-split-at-K} and \(K\le N\),
\begin{equation}\label{eq:loss}
 -\ln|\rho|+2m_K\min(a_n,\beta_n)q_n\ge(L+\gamma)K,
\end{equation}
which gives \eqref{eq:midpoint-error}.
\end{proof}

\section{Singular continuous spectrum}\label{sec:singular-proof}

In this section we prove the supercritical part of Theorem~\ref{th:main}\textup{(ii)}.
By \eqref{eq:known-cases} and Section~\ref{sec:main}, it suffices to consider \(0<\beta,\delta\le L<R\).
Suppose \(H_\theta u=Eu\) for a nonzero real \(u\in\ell^2(\Z)\).
Without loss of generality assume \(u(0)=1\). Then
\begin{equation}\label{eq:normalized}
 \lim_{|j|\to\infty}\|U(j)\|=0.
\end{equation}
As in Section~\ref{sec:arithmetic}, assume that \eqref{eq:excess} holds for infinitely many \(N\).

\subsection{Case I. Gordon's three blocks}

\begin{lemma}\label{lem:caseI}
If \(2N|h|\le |t|\), then
\begin{align}
 \|(A^E_{q_n}(\theta))^{-1}U(0)-U(-q_n)\|&\le e^{-\gamma q_n/2}\label{eq:backward-error}\\
\shortintertext{and}
 \|A^E_{q_n}(\theta)U(q_n)-U(2q_n)\|&\le e^{-\gamma q_n/2}.\label{eq:forward-error}
\end{align}
\end{lemma}

\begin{proof}
We only prove \eqref{eq:forward-error}. The proof of \eqref{eq:backward-error} is similar.
Since \(q_n\alpha=p_n+h\),
\[
 A^E_{q_n}(\theta)U(q_n)-U(2q_n)
 =\big[A^E_{q_n}(\theta)-A^E_{q_n}(\theta+h)\big]U(q_n).
\]
By \eqref{eq:ar-exponent-gap}, \(a_n<\beta_n\).
For \(0\le z\le z+s\le q_n\), by \eqref{eq:num-reflected} with \(\theta'=\theta\)
and \(A^E_0=\mathrm{Id}\), we obtain
\begin{equation}\label{eq:singular-subinterval}
 \|A^E_s(\theta+z\alpha)\|\le e^{(L-a_n+\varepsilon)q_n}.
\end{equation}
By standard telescoping and \eqref{eq:singular-subinterval},
\[
 \|A^E_{q_n}(\theta)U(q_n)-U(2q_n)\|
 \le C\|u\|_{\ell^2}q_n|h|e^{(L-a_n+\varepsilon)q_n}.
\]
By \eqref{eq:scale-beta} and \eqref{eq:ar-exponent-sum}, we obtain \eqref{eq:forward-error}.
\end{proof}

Apply the Cayley--Hamilton identity \(A+A^{-1}=(\operatorname{tr}A)\mathrm{Id}\)
with \(A=A^E_{q_n}(\theta)\) to \(U(0)\) and \(U(q_n)\).
Since \(AU(0)=U(q_n)\), by \eqref{eq:backward-error} and \eqref{eq:forward-error}, we obtain
\begin{align}
 \|(\operatorname{tr} A^E_{q_n}(\theta))U(0)-U(q_n)-U(-q_n)\|
 &\le e^{-\gamma q_n/2}\label{eq:trace-at-origin}\\
\shortintertext{and}
 \|(\operatorname{tr} A^E_{q_n}(\theta))U(q_n)-U(0)-U(2q_n)\|
 &\le e^{-\gamma q_n/2}.\label{eq:trace-at-qn}
\end{align}
If Case~I occurs infinitely often, by \eqref{eq:normalized}, \eqref{eq:trace-at-origin} and \(u(0)=1\),
\(\operatorname{tr} A^E_{q_n}(\theta)\to0\) along this subsequence.
By \eqref{eq:normalized} and \eqref{eq:trace-at-qn}, \(U(0)=0\), a contradiction.

\subsection{Case II. Reflection about \texorpdfstring{\(K/2\)}{K/2}}

Assume \(2N|h|>|t|\). By Lemma~\ref{lem:arith}\textup{(II)}, \(K=m_Kq_n+k\) with \(m_K\ge1\).
Put \(y=\lceil K/2\rceil\) and \(\widetilde u(j)=u(K-j)\).
By \eqref{eq:rho-at-K}, \(H_{\theta-\rho}\widetilde u=E\widetilde u\).
Write \(\widetilde U(j)=(u(K-j),u(K-j+1))^{\mathsf T}\).

\begin{lemma}\label{lem:caseII}
For some \(\sigma_K\in\{-1,1\}\),
\begin{equation}\label{eq:reflection-origin-error}
 \|U(0)-\sigma_K\widetilde U(0)\|
 \le C|\rho|^{1/2}\|A^E_y(\theta)\|+C|\rho|\sum_{j=1}^y\|A^E_j(\theta)\|.
\end{equation}
\end{lemma}

\begin{proof}
Let \(W_j=u(j)\widetilde u(j+1)-u(j+1)\widetilde u(j)\). By the equations for \(u\) and \(\widetilde u\),
\begin{equation}\label{eq:reflection-wronskian}
 W_j-W_{j-1}=(v(\theta+j\alpha)-v(\theta+j\alpha-\rho))u(j)\widetilde u(j).
\end{equation}
Since \(W_j\to0\) as \(j\to-\infty\), summing \eqref{eq:reflection-wronskian}, we obtain
\begin{equation}\label{eq:reflection-wronskian-bound}
 \sup_j|W_j|\le C|\rho|\sum_{j\in\Z}|u(j)\widetilde u(j)|
 \le C|\rho|\|u\|_{\ell^2}^2.
\end{equation}
At \(y=\lceil K/2\rceil\), we have (see \cite[Theorem~4.2]{JL24})
\[
 \|U(y)-\widetilde U(y)\|\,\|U(y)+\widetilde U(y)\|
 =|W_{y-1}|\,O(1).
\]
Thus by \eqref{eq:reflection-wronskian-bound}, for some \(\sigma_K\in\{-1,1\}\),
\begin{equation}\label{eq:reflectsign}
 \|U(y)-\sigma_K\widetilde U(y)\|\le C|\rho|^{1/2}.
\end{equation}
Since \(H_{\theta-\rho}\widetilde u=E\widetilde u\), by standard telescoping,
\begin{equation}\label{eq:reflection-telescoping}
 \begin{aligned}
 \|(A^E_y(\theta))^{-1}\widetilde U(y)-\widetilde U(0)\|
 &\le C|\rho|\sum_{j=1}^y\|A^E_j(\theta)\|\,|\widetilde u(j-1)|\\
 &\le C|\rho|\sum_{j=1}^y\|A^E_j(\theta)\|.
 \end{aligned}
\end{equation}
Since \(U(0)=(A^E_y(\theta))^{-1}U(y)\), by \eqref{eq:reflectsign} and \eqref{eq:reflection-telescoping}, we obtain \eqref{eq:reflection-origin-error}.
\end{proof}

\begin{lemma}\label{lem:reflecttransport}
We have
\begin{align}
 |\rho|^{1/2}\|A^E_y(\theta)\|&\le e^{-\gamma K/4}\label{eq:reflection-full-transfer}\\
\shortintertext{and}
 |\rho|\max_{1\le j\le y}\|A^E_j(\theta)\|&\le e^{-\gamma K/4}.\label{eq:reflection-prefix-transfer}
\end{align}
\end{lemma}

\begin{proof}
By \eqref{eq:cf-approx}, \eqref{eq:scale-beta} and \eqref{eq:ar-exponent-min}, \(q_{n+1}\ge8q_n\).
Take \(r=\lfloor d/2\rfloor\). By \eqref{eq:spacing}, \eqref{eq:ar-exponent-min} and \(\delta\le L\), \(r\ge1\).
Since \(K=m_Kq_n+k\), we have
\[
\begin{aligned}
 m_K=2j&:\quad jq_n<\frac K2=jq_n+\frac k2<jq_n+k,\\
 m_K=2j+1&:\quad jq_n+k<\frac K2=jq_n+\frac{q_n+k}{2}<(j+1)q_n.
\end{aligned}
\]
Since \(y=\lceil K/2\rceil\), we have
\begin{equation}\label{eq:reflection-sites}
 \#(\mathcal S\cap(0,y))=\#(\mathcal S\cap(0,K/2))=m_K
\end{equation}
and
\begin{equation}\label{eq:reflection-distance}
 y-z\ge\frac d2\ge r,\qquad z\in\mathcal S\cap(0,y).
\end{equation}
By \eqref{eq:reflection-sites}, \eqref{eq:reflection-distance} and \(2r\le d\), the \(m_K\) intervals
\[
 [z-r,z+r-1],\qquad z\in\mathcal S\cap(0,y),
\]
are disjoint and contained in \([0,y-1]\) (Figure~\ref{fig:reflect-path}).

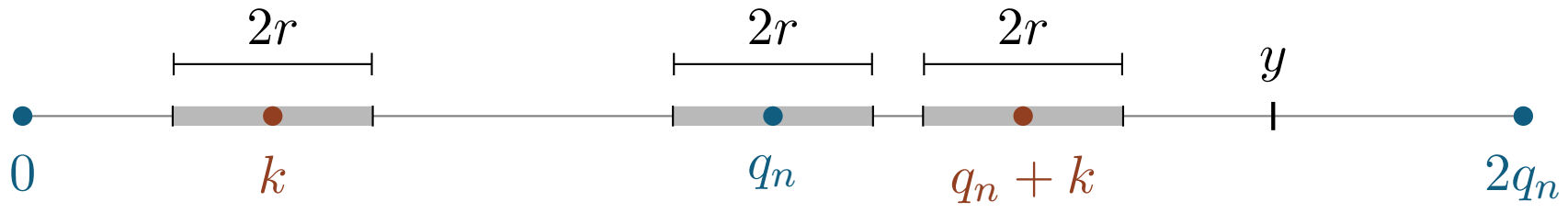
\begin{figure}[htbp]
\centering
\begin{tikzpicture}[x=.36cm,y=.68cm,font=\small]
 \draw[gray] (0,0)--(30,0);
 \foreach \p in {5,15,20}{
   \draw[gray!55,line width=4pt] (\p-2,0)--(\p+2,0);
   \draw (\p-2,-.11)--(\p-2,.11) (\p+2,-.11)--(\p+2,.11);
   \draw[|-|] (\p-2,.55)--(\p+2,.55) node[midway,above] {\(2r\)};
 }
 \foreach \p/\site/\shadecolor in {0/0/amoblue,5/k/amorust,15/q_n/amoblue,20/{q_n+k}/amorust,30/{2q_n}/amoblue}{
   \fill[\shadecolor] (\p,0) circle (2pt);
   \node[below=4pt,text=\shadecolor] at (\p,0) {\(\site\)};
 }
 \draw[black,thick] (25,-.15)--(25,.15);
 \node[above=3pt] at (25,0) {\(y\)};
\end{tikzpicture}
\caption{For \(K=3q_n+k\), the three gray intervals have total length \(6r\).}
\label{fig:reflect-path}
\end{figure}

For each such \(z\), by \eqref{eq:ar-divisors} and \eqref{eq:K-upper},
\[
 D_z\le\frac{|t|+K|h|}{q_n}
 \le\frac{2|t|}{q_n}+\frac{|h|}{2}\le C e^{-\min(a_n,\beta_n)q_n}.
\]
By Lemma~\ref{lem:resonant-centered-transfer}, \eqref{eq:spacing} and \(\delta\le L\),
\begin{equation}\label{eq:reflection-block}
 e^{-2Lr}\|A^E_{2r}(\theta+(z-r)\alpha)\|
 \le e^{\varepsilon q_n}(e^{-Ld}+D_z)
 \le e^{-(\min(a_n,\beta_n)-\varepsilon)q_n}.
\end{equation}

Applying \eqref{eq:reflection-block} on the \(m_K\) intervals of length \(2r\) and
\eqref{eq:transfer-upper} on the remaining intervals of total length \(y-2rm_K\) (see Figure~\ref{fig:reflect-path}), we obtain
\begin{equation}\label{eq:reflecttransport}
 \|A^E_y(\theta)\|\le e^{Ly-m_K\min(a_n,\beta_n)q_n+\varepsilon K}
 \le e^{LK/2-m_K\min(a_n,\beta_n)q_n+\varepsilon K},
\end{equation}
where we used \(y\le(K+1)/2\) and \(m_Kq_n\le K\).
By \eqref{eq:midpoint-error} and \eqref{eq:reflecttransport}, we obtain \eqref{eq:reflection-full-transfer}.

For \(1\le j\le y\), at least \(m_K-1\) of the \(m_K\) intervals lie entirely in
\([0,j-1]\) or \([j,y-1]\). Thus by \eqref{eq:transfer-upper} and \eqref{eq:reflection-block},
\begin{equation}\label{eq:reflection-partial}
 \|A^E_j(\theta)\|\,\|A^E_{y-j}(\theta+j\alpha)\|
 \le e^{LK/2-(m_K-1)\min(a_n,\beta_n)q_n+\varepsilon K}.
\end{equation}
Since \(A^E_j(\theta)=A^E_{y-j}(\theta+j\alpha)^{-1}A^E_y(\theta)\) and
\(\|A^{-1}\|=\|A\|\) for \(A\in\mathrm{SL}(2,\R)\), by \eqref{eq:reflecttransport} and \eqref{eq:reflection-partial},
\[
 \begin{aligned}
 \|A^E_j(\theta)\|^2
 &\le \|A^E_j(\theta)\|\,\|A^E_{y-j}(\theta+j\alpha)\|\,\|A^E_y(\theta)\|\\
 &\le e^{LK-(2m_K-1)\min(a_n,\beta_n)q_n+\varepsilon K}.
 \end{aligned}
\]
By \eqref{eq:rho-bound}, \(|\rho|\le |h|/2\le e^{-\min(a_n,\beta_n)q_n}\).
Thus by \eqref{eq:midpoint-error},
\[
 |\rho|\max_{1\le j\le y}\|A^E_j(\theta)\|
 \le |\rho|^{1/2}e^{LK/2-m_K\min(a_n,\beta_n)q_n+\varepsilon K}
 \le e^{-\gamma K/4}.\qedhere
\]
\end{proof}

\begin{proof}[\normalfont\bfseries Proof of Theorem~\ref{th:main}\textup{(ii)}]
By \eqref{eq:trace-at-origin} and \eqref{eq:trace-at-qn}, Case~I occurs only finitely often.
In Case~II, \(K>q_n\to\infty\). By \eqref{eq:normalized}, \eqref{eq:reflection-origin-error}, \eqref{eq:reflection-full-transfer} and \eqref{eq:reflection-prefix-transfer},
\[
 1=|u(0)|\le |u(K)|+C(1+y)e^{-\gamma K/4}\longrightarrow0,
\]
a contradiction. Thus \(H_\theta\) has no eigenvalues.
\end{proof}

\FloatBarrier

\section*{Acknowledgments}
S. Jitomirskaya's work was supported by NSF grants DMS-2052899 and
DMS-2155211 and by Simons Foundation grant 896624.
W. Liu would like to thank the Simons Institute for the Theory of Computing
for its hospitality during his visit. His work was supported in part by
NSF grant DMS-2246031 and by the 2026--2027 AMS Centennial Fellowship.

\section*{AI usage}
 The authors realized the correct form of the threshold soon after the conjecture of \cite{Jit95} was disproved in \cite{LiuDist}. They had a good idea of how to prove the localization part using the arguments of \cite{LiuComp} although expected more bookkeeping than it ultimately required, and planned this as a problem for a good postdoc. They were stuck at the singular continuous
part of Theorem~\ref{th:main}.  After they learned that LLM has produced the result for others they guided Astra 6.2 to output a draft
of about 60 pages proposing proofs of both results. The 
idea provided by Astra that they were missing for the singular continuous part of the argument was to use phase resonances to sharpen the bounds on the numerators of Green's
functions, as the second author had done with frequency resonances
in~\cite{LiuComp}. We found the draft difficult to follow and wrote this
paper without using any of its lemmas. 

\begingroup
\small
\bibliographystyle{alpha} % abbrv
\bibliography{main}
\endgroup

\begin{flushleft}\small
\textsc{Svetlana Jitomirskaya}\\
Department of Mathematics, University of California, Berkeley, CA 94720, USA\\
\href{mailto:sjitomi@berkeley.edu}{\nolinkurl{sjitomi@berkeley.edu}}\\[.7\baselineskip]
\textsc{Wencai Liu}\\
Department of Mathematics, Texas A\&M University, College Station, TX 77843-3368, USA\\
\href{mailto:liuwencai1226@gmail.com}{\nolinkurl{liuwencai1226@gmail.com}},
\href{mailto:wencail@tamu.edu}{\nolinkurl{wencail@tamu.edu}}
\end{flushleft}
\end{document}